%% file: main.tex
\documentclass[11pt]{article}
\usepackage[utf8]{inputenc}
\usepackage[T1]{fontenc}
\usepackage{lmodern}
\usepackage[letterpaper,margin=0.82in]{geometry}
\usepackage{amsmath,amssymb,graphicx,booktabs,longtable,array,calc,multirow,textcomp}
\usepackage[font=small,labelfont=bf]{caption}
\usepackage{xcolor}
\usepackage[colorlinks=true,linkcolor=blue!45!black,urlcolor=blue!45!black,citecolor=blue!45!black]{hyperref}
\title{An oxygen transport framework with homeostasis-based calibration for magnetic resonance oximetry using perfusion and susceptibility MRI}
\author{Yen-Peng Liao$^{1}$, Yonggang Lu$^{1}$, Yu Liu$^{1}$\\[5pt]
\small $^{1}$Department of Radiology, Medical College of Wisconsin, Milwaukee, WI 53226, USA\\
\small Corresponding author: Yu Liu, \href{mailto:yuliu@mcw.edu}{yuliu@mcw.edu}}
\date{}
\begin{document}
\maketitle
\begin{abstract}
A framework was developed for estimating brain tissue oxygen tension from perfusion and susceptibility MRI without prescribing a reference oxygen tension. Cerebral blood flow measured by arterial spin labeling was combined with oxygen extraction fraction (OEF) and deoxygenated blood volume estimated by joint quantitative susceptibility mapping and quantitative BOLD imaging. The model relates tissue oxygen tension to OEF and the ratio of oxygen transfer conductance to blood flow. Normal brain regions within an individual were assumed to have similar tissue oxygen tensions and a common effective oxygen permeability--surface area product per unit blood volume (\(\kappa\)). Autofocusing (AF) estimates this common parameter and the homeostatic tissue oxygen tension by minimizing interregional variance. Individual and group calibrations were compared across six brain regions in 41 PennLEAD participants aged 15--17 years. Simulations assessed sensitivity to measurement errors. Group AF yielded a homeostatic tissue oxygen tension of 26.78 mmHg and \(\tilde{\kappa}^{\mathrm{AF}}=28.47\) s\(^{-1}\). Individual estimates averaged \(26.27\pm2.44\) mmHg and \(27.80\pm5.15\) s\(^{-1}\), respectively. The group interregional standard deviation (SD) was 0.131 mmHg. Regional regression and leave-one-region-out analysis supported a common transport parameter across regions. Individual calibration reduced the mean within-participant interregional SD from 0.487 to 0.302 mmHg. The mean absolute difference between cortical gray matter and white matter changed only from 0.236 to 0.234 mmHg. Omitting the pallidum produced the largest change in \(\kappa\) in 38 of 41 participants. The reference diffusion model yielded an effective oxygen-exchanging fraction of approximately 33\% of cerebral blood volume. Simulations showed that errors in OEF and conductance had greater relative effects under hypoxia. Normal brain regions provide an internal reference for participant-specific calibration. Application to lesions requires assessment of oxygen transport in pathological tissue.
\end{abstract}

\section{INTRODUCTION}\label{introduction}

Tissue oxygen tension (\(p\mathrm{O}_2\)) reflects the local balance between oxygen delivery and consumption and depends on how readily oxygen moves from blood into tissue. Mapping its spatial distribution could aid the assessment of tumor hypoxia, ischemic stroke, and traumatic brain injury, as well as studies of brain function and neurodegeneration (\hyperlink{ref:35}{Hillestad et al., 2020}; \hyperlink{ref:76}{Read et al., 1998}; \hyperlink{ref:68}{Nortje and Gupta, 2006}; \hyperlink{ref:86}{Thompson et al., 2003}; \hyperlink{ref:67}{Nielsen et al., 2017}). Electrodes and optical probes measure tissue \(p\mathrm{O}_2\) directly at selected sites (\hyperlink{ref:49}{Keeley and Mann, 2019}; \hyperlink{ref:72}{Pennings et al., 2008}). Pimonidazole staining and analysis of hypoxia-responsive gene expression can identify hypoxic regions in tissue samples (\hyperlink{ref:38}{Hompland et al., 2018}; \hyperlink{ref:35}{Hillestad et al., 2020}). The limited spatial coverage of invasive sampling motivates the development of noninvasive methods for mapping tissue \(p\mathrm{O}_2\).

Positron emission tomography (PET) with \textsuperscript{18}F-fluoromisonidazole (\textsuperscript{18}F-FMISO) detects hypoxia (\hyperlink{ref:31}{Gerstner et al., 2016}; \hyperlink{ref:76}{Read et al., 1998}) and, with mathematical modeling, can yield tissue \(p\mathrm{O}_2\) maps (\hyperlink{ref:16}{Chakhoyan et al., 2017}). Oxygen-15 PET quantifies cerebral blood flow (CBF), oxygen extraction fraction (OEF), and oxygen metabolism (\hyperlink{ref:41}{Ibaraki et al., 2008}; \hyperlink{ref:26}{Fan et al., 2020}).

MRI offers a noninvasive means of assessing tissue oxygenation and allows repeated examinations without ionizing radiation. Clinical studies have investigated tissue hypoxia in relation to blood flow, blood volume, oxygen extraction, oxygen consumption, and microvascular oxygen transport (\hyperlink{ref:64}{Menon et al., 2004}; \hyperlink{ref:31}{Gerstner et al., 2016}; \hyperlink{ref:89}{Veenith et al., 2016}; \hyperlink{ref:67}{Nielsen et al., 2017}). Various MRI techniques have been developed to characterize these physiological processes. OEF can be estimated using quantitative blood oxygenation level--dependent (qBOLD) imaging and its combination with quantitative susceptibility mapping (QSM), known as QQ (\hyperlink{ref:33}{He and Yablonskiy, 2007}; \hyperlink{ref:19}{Cho et al., 2021}). Oxygen-enhanced MRI measures tissue response to an oxygen challenge (\hyperlink{ref:69}{O'Connor et al., 2016}), while diffusion-weighted and dynamic contrast-enhanced (DCE) MRI have been used to assess tumor hypoxia by combining imaging parameters associated with oxygen supply and consumption (\hyperlink{ref:35}{Hillestad et al., 2020}; \hyperlink{ref:38}{Hompland et al., 2018}).

A central challenge in quantitative MRI is to relate these measurements to the oxygen tension in tissue. Models of oxygen transport from blood to tissue (\hyperlink{ref:87}{Vafaee and Gjedde, 2000}; \hyperlink{ref:88}{Valabrègue et al., 2003}; \hyperlink{ref:45}{Jespersen and Østergaard, 2012}; \hyperlink{ref:80}{Secomb et al., 2020}; \hyperlink{ref:10}{Bing et al., 2024}) have been used to estimate the cerebral metabolic rate of oxygen (\(\mathrm{CMRO}_2\)) and tissue \(p\mathrm{O}_2\) from MRI (\hyperlink{ref:30}{Germuska et al., 2019}; \hyperlink{ref:67}{Nielsen et al., 2017}; \hyperlink{ref:84}{Stadlbauer et al., 2018}). Integrating MRI measurements of CBF and OEF into such models has also enabled estimation of effective oxygen diffusivity (\hyperlink{ref:30}{Germuska et al., 2019}; \hyperlink{ref:52}{Kufer et al., 2022}).

Estimating tissue \(p\mathrm{O}_2\) requires both the oxygen tension in capillary blood and the drop in oxygen tension from blood to tissue. For a given rate of oxygen consumption, the magnitude of this drop depends on the conductance of the transport pathway (\hyperlink{ref:80}{Secomb et al., 2020}). A key question is therefore how to estimate this conductance from the available imaging data without prescribing a reference tissue \(p\mathrm{O}_2\).

Normal brain regions may provide an internal reference for this purpose. Similar tissue oxygen tensions have been reported across species with markedly different cerebral metabolic rates (\hyperlink{ref:34}{Herculano-Houzel and Rothman, 2022}). Cerebral microvascular networks also share organizational features across regions with different metabolic demands (\hyperlink{ref:46}{Ji et al., 2021}). These observations led us to ask whether regional differences in blood flow, blood volume, and oxygen extraction are consistent with a shared oxygen transport parameter and similar tissue oxygen tensions within an individual.

We developed a framework for estimating brain tissue \(p\mathrm{O}_2\) from perfusion and susceptibility MRI. The framework combines CBF measured by arterial spin labeling (ASL) with QQ-derived OEF and cerebral blood volume (CBV) estimated from deoxygenated blood volume (DBV). The hypothesis of tissue oxygen homeostasis provides a basis for calibrating the model across normal brain regions.

Numerical simulations were performed to evaluate the sensitivity of the estimated tissue \(p\mathrm{O}_2\) to measurement errors and regional differences in oxygen transport. Individual and group calibrations were compared using data from the PennLEAD dataset (OpenNeuro ds007116, \hyperlink{ref:63}{Markiewicz et al., 2021}; \hyperlink{ref:81}{Sevchik et al., 2026}). Regional linear regression (LR) and leave-one-region-out (LORO) analysis were used to assess regional agreement and the influence of each reference region, respectively. The microvascular properties implied by the calibration and the effects of different conductance models on tissue \(p\mathrm{O}_2\) were also examined.

\section{METHODS}\label{methods}

\subsection{Theory}\label{theory}

\subsubsection{Oxygen Balance and Tissue Oxygen Tension}\label{oxygen-balance-and-tissue-oxygen-tension}

Figure~\ref{fig:1} illustrates the oxygen transport model consisting of three compartments: the intravascular space, extravascular tissue, and mitochondria. Oxygen transport between these compartments can be represented by serial oxygen-transfer resistances (\hyperlink{ref:14}{Buxton, 2024}). Under steady-state conditions, \(\mathrm{CMRO}_2\) is given by the Fick principle (\hyperlink{ref:27}{Fantini et al., 2016}):

\begin{equation}\label{eq:1}
\mathrm{CMRO}_{2} = F\ C_{a}\ E
\end{equation}

where \(F\) denotes CBF, \(C_a\) is arterial oxygen content, and \(E\) denotes OEF. The effective oxygen-transfer conductance (\(L_c\)) from the intravascular space to the perivascular tissue incorporates the resistances associated with oxygen transport along this pathway. In the present model, oxygen exchange between blood and tissue is assumed to occur exclusively within the capillary compartment. Under steady-state conditions:

\begin{equation}\label{eq:2}
\mathrm{CMRO}_{2}\  = L_{c}\left( p_{c} - p_{t} \right)
\end{equation}

where \(p_{c}\) and \(p_{t}\) denote the effective oxygen tensions of capillary blood and perivascular tissue, respectively (Figure~\ref{fig:1}). By combining Eqs. \eqref{eq:1} and \eqref{eq:2}, \(p_{t}\) can be expressed as

\begin{equation}\label{eq:3}
p_{t} = p_{c} - \frac{F\ C_{a}\ E}{L_{c}}
\end{equation}

The capillary-to-tissue oxygen tension difference is defined as \(\Delta p=p_c-p_t\).

Assuming that mitochondrial \(p\mathrm{O}_2\) (\(p_{\mathrm{mit}}\)) is negligible (\hyperlink{ref:87}{Vafaee and Gjedde, 2000}), oxygen transport from tissue to mitochondria can be expressed as

\begin{equation}\label{eq:4}
\mathrm{CMRO}_{2} = L_{t}p_{t}
\end{equation}

where \(L_{t}\) denotes the effective oxygen-transfer conductance from the extravascular tissue to the mitochondria. As illustrated in Figure~\ref{fig:1}, the overall oxygen-transfer conductance (\(L_{\mathrm{total}}\)) can be expressed using the serial resistance relationship:

\begin{equation}\label{eq:5}
\frac{\ 1}{L_{\mathrm{total}}} = \frac{\ 1}{L_{c}} + \frac{\ 1}{L_{t}}
\end{equation}

Accordingly, the overall oxygen transport from capillary blood to mitochondria is given by

\begin{equation}\label{eq:6}
\mathrm{CMRO}_{2} = L_{\mathrm{total}}p_{c}
\end{equation}

\subsubsection{Effective Capillary Oxygen Tension}\label{effective-capillary-oxygen-tension}

Under the assumption that oxygen extraction occurs exclusively within the capillary compartment, the arterial and venous oxygen tensions represent the inlet and outlet oxygen tensions of the capillary compartment, respectively. \(p_{c}\) can therefore be derived from OEF based on the hemoglobin--oxygen dissociation relationship under a given arterial \(p\mathrm{O}_2\) (\hyperlink{ref:30}{Germuska et al., 2019}; \hyperlink{ref:87}{Vafaee and Gjedde, 2000}). The relationship between blood oxygen saturation and \(p\mathrm{O}_2\) can be described by the Hill equation:

\begin{equation}\label{eq:7}
Y(p) = \frac{p^{h}}{p^{h} + p_{50}^{h}}
\end{equation}

where \emph{Y}(\emph{p}) is the fractional oxygen saturation, \emph{p} is the blood \(p\mathrm{O}_2\), \(p_{50}\) is the \(p\mathrm{O}_2\) at which hemoglobin is 50\% saturated, and \emph{h} is the Hill coefficient. The arterial oxygen saturation (\(Y_{a}\)) is given by \(Y_{a}\) = \emph{Y}(\(p_{a}\)), where \(p_{a}\) is the arterial \(p\mathrm{O}_2\).

\(C_{a}\) is given by the sum of hemoglobin-bound and dissolved oxygen (\hyperlink{ref:10}{Bing et al., 2024}):

\begin{equation}\label{eq:8}
C_{a} = \frac{1000}{V_{m}}\left( \mathcal{B}_{\mathrm{O}_2}C_{\mathrm{Hb}}Y_{a} + \alpha_{b}p_{a} \right)
\end{equation}

where \(\mathcal{B}_{\mathrm{O}_2}\) is the Hüfner constant, \(C_{\mathrm{Hb}}\) is the hemoglobin concentration, \(\alpha_{b}\) is the blood oxygen solubility, and \(V_{m}\) is the molar gas volume at 37 °C.

The blood oxygen content at a given \(p\mathrm{O}_2\) is approximated by

\begin{equation}\label{eq:9}
C(p) = C_{\mathrm{Hb},\mathrm{max}}Y(p)
\end{equation}

where \(C_{\mathrm{Hb},\mathrm{max}}\) is the effective oxygen capacity, calibrated as \(C_{\mathrm{Hb},\mathrm{max}}\) = \(C_{a}\)/\(Y_{a}\) to satisfy the arterial boundary condition \emph{C}(\(p_{a}\)) = \(C_{a}\).

For a given \(E\), the venous oxygen saturation (\(Y_{v}\)) can be expressed as

\begin{equation}\label{eq:10}
Y_{v}(E) = \frac{C\left\lbrack p_{v}(E) \right\rbrack}{C_{\mathrm{Hb},\mathrm{max}}} = Y_{a}(1 - E)
\end{equation}

where \(p_{v}\)(\emph{E}) is the venous \(p\mathrm{O}_2\). Analytic inversion of the Hill equation yields

\begin{equation}\label{eq:11}
p_{v}(E) = p_{50}\left\lbrack \frac{Y_{a}(1 - E)}{1 - Y_{a}(1 - E)} \right\rbrack^{1/h}
\end{equation}

The derivative of the calibrated oxygen content with respect to \emph{p} is given by

\begin{equation}\label{eq:12}
\beta(p) = \frac{\mathrm{d}C(p)}{\mathrm{d}p} = \frac{C_{a}}{Y_{a}}\frac{hp_{50}^{h}p^{h - 1}}{\left( p^{h} + p_{50}^{h} \right)^{2}}
\end{equation}

For an infinitesimal decrease in blood \(p\mathrm{O}_2\) along the capillary, the corresponding oxygen transfer rate is \(F\beta(p)\,\mathrm{d}p\). Assuming negligible \(p_{\mathrm{mit}}\), the corresponding differential oxygen-transfer conductance (\(\mathrm{d}L\)) is given by

\begin{equation}\label{eq:13}
\mathrm{d}L = \frac{F\beta(p)}{p}\,\mathrm{d}p
\end{equation}

By integrating Eq. \eqref{eq:13} along the capillary from the arterial to the venous end, \(L_{\mathrm{total}}\) is obtained as

\begin{equation}\label{eq:14}
L_{\mathrm{total}} = F\int_{p_{v}(E)}^{p_{a}}\frac{\beta(p)}{p}\,\mathrm{d}p
\end{equation}

By combining Eqs. \eqref{eq:1}, \eqref{eq:6}, and \eqref{eq:14}, \(p_c\) can be expressed as

\begin{equation}\label{eq:15}
p_{c}(E) = \frac{C_{a}\ E}{\int_{p_{v}(E)}^{p_{a}}\frac{\beta(p)}{p}\,\mathrm{d}p}
\end{equation}

The integral was evaluated numerically using the trapezoidal rule.

\subsubsection{Effective Oxygen Permeability--Surface Area Product}\label{effective-oxygen-permeabilitysurface-area-product}

Intravascular oxygen diffusion and permeation across the capillary wall act in series. The resistance to oxygen transfer from the intravascular space to perivascular tissue is therefore

\begin{equation}\label{eq:16}
\frac{1}{L_c}=\frac{1}{L_{\mathrm{wall}}}+\frac{1}{L_b}
\end{equation}

where \(L_{\mathrm{wall}}\) and \(L_b\) denote the conductances of the capillary wall and the intravascular diffusion pathway, respectively.

\(L_{\mathrm{wall}}\) can be expressed as

\begin{equation}\label{eq:17}
L_{\mathrm{wall}} = \alpha_{t}P_{\mathrm{wall}}S
\end{equation}

where \(\alpha_{t}\) is tissue oxygen solubility, \(P_{\mathrm{wall}}\) is the oxygen permeability of the capillary wall, and \(S\) is the capillary surface area.

For intravascular media arranged in series, the diffusion resistances add to give

\begin{equation}\label{eq:18}
\frac{1}{L_b}=\frac{1}{S}\sum_i\frac{1}{\alpha_i D_i g_i}
\end{equation}

Here, \(i\) indexes the intravascular media along the diffusion pathway. Each medium has oxygen solubility \(\alpha_i\), oxygen diffusivity \(D_i\), and a geometric factor \(g_i\) normalized to \(S\). For a uniform layer of thickness \(d_i\) and area \(S\), \(g_i=1/d_i\).

For a given blood oxygen solubility \(\alpha_b\), the resistance in Eq. \eqref{eq:18} can be expressed in terms of an effective intravascular diffusivity \(D_b\) and an effective geometric factor \(g_b\) as

\begin{equation}\label{eq:19}
L_b=\alpha_b D_b g_b S
\end{equation}

The total resistance constrains the product \(D_b g_b\) for a given \(\alpha_b\). Section~\ref{reference-physiological-parameters} describes the calculation of each factor. Combining Eqs. \eqref{eq:16}, \eqref{eq:17}, and \eqref{eq:19} gives the effective oxygen permeability (\(P^*\)) of the combined pathway

\begin{equation}\label{eq:20}
P^*=\left(\frac{1}{P_{\mathrm{wall}}}+\frac{\alpha_t}{\alpha_b D_b g_b}\right)^{-1}
\end{equation}

The resulting conductance is

\begin{equation}\label{eq:21}
L_{c} = \alpha_{t}P^*S
\end{equation}

where \(P^*S\) is the effective oxygen permeability--surface area product.

\subsubsection{Vascular Volume and Oxygen-Transfer Conductance}\label{vascular-volume-and-oxygen-transfer-conductance}

Let \(V_b\) denote the CBV fraction and \(\zeta\) denote the effective fraction of total blood volume involved in oxygen exchange. Assuming cylindrical vessel geometry, the effective oxygen exchange surface area can be expressed as

\begin{equation}\label{eq:22}
S=\frac{2\zeta V_b}{\bar r}
\end{equation}

where \(\bar r\) is the effective mean radius of the oxygen-exchanging vessels. By combining Eqs. \eqref{eq:21} and \eqref{eq:22}, \(L_c\) can be expressed as

\begin{equation}\label{eq:23}
L_c=\alpha_t\kappa V_b
\end{equation}

where \(\kappa\) is the effective oxygen permeability--surface area product per unit blood volume (s\(^{-1}\)), defined as

\begin{equation}\label{eq:24}
\kappa=\frac{2P^*\zeta}{\bar r}
\end{equation}

By substituting Eq. \eqref{eq:23} into Eq. \eqref{eq:3}, \(p_t\) can be expressed as

\begin{equation}\label{eq:25}
p_t=p_c(E)-\frac{FC_aE}{\alpha_t\kappa V_b}
\end{equation}

For given blood-side parameters, \(p_t\) can therefore be determined from CBF, OEF, and CBV once \(\kappa\) has been established.

\subsubsection{Homeostasis-Based Calibration}\label{homeostasis-based-calibration}

Despite regional differences in oxygen metabolism, the cerebral microvascular networks exhibit similar topological properties, with vascular density varying according to regional metabolic demands (\hyperlink{ref:46}{Ji et al., 2021}). The mean capillary diameters in the human cerebral cortex and deep white matter (WM) are also similar (6.46 and 6.26 \(\mu\)m, respectively; \hyperlink{ref:15}{Cassot et al., 2006}; \hyperlink{ref:66}{Mozumder et al., 2019}). Furthermore, similar \(p_{t}\) values in gray matter (GM) and WM have been obtained using a three-dimensional oxygen transport model (\hyperlink{ref:10}{Bing et al., 2024}).

For region \(i\), let \(p_{t,i}\) denote the representative tissue oxygen tension and \(\kappa_i\) the regional oxygen transport parameter. If \(\kappa_i\) is uniform within the region, Eq. \eqref{eq:25} can be expressed as

\begin{equation}\label{eq:26}
p_{t,i}=A_i-\frac{B_i}{\kappa_i}
\end{equation}

For voxelwise inputs, the regional quantities are

\begin{equation}\label{eq:27}
A_i=\overline{p_{c,i}},\qquad B_i=\overline{\left(\frac{\mathrm{CMRO}_2}{\alpha_t V_b}\right)_i}
\end{equation}

where overbars denote spatial averages within a region. With these inputs, \(p_{t,i}\) equals the regional mean of the reconstructed \(p_t\).

Normal brain regions within an individual are hypothesized to share a common \(\kappa\) and maintain similar \(p_t\) values at rest. The corresponding homeostatic reference values are denoted by \(\tilde{\kappa}\) and \(\tilde{p}_t\), respectively. Under this hypothesis, \(\kappa_i\approx\tilde{\kappa}\) and \(p_{t,i}\approx\tilde{p}_t\), giving
\[
 A_i\approx\tilde{p}_t+\frac{B_i}{\tilde{\kappa}}.
\]
The physiological correspondence between \(\tilde{p}_t\) and the effective perivascular \(p_t\) remains an open question.

For each candidate \(\kappa>0\), \(p_{t,i}(\kappa)=A_i-B_i/\kappa\) is evaluated in all regions. Autofocusing (AF) estimates \(\tilde{\kappa}\) by minimizing the interregional variance of these values:

\begin{equation}\label{eq:28}
\tilde{\kappa}^{\mathrm{AF}} = \underset{\kappa > 0}{\arg\min}\mspace{6mu}\operatorname{Var}_{i}\left( A_{i} - \frac{B_{i}}{\kappa} \right)
\end{equation}

The objective in Eq. \eqref{eq:28} is quadratic in \(x=1/\kappa\). Its minimum gives

\begin{equation}\label{eq:29}
\tilde{\kappa}^{\mathrm{AF}} = \frac{\operatorname{Var}(B)}{\operatorname{Cov}(A,B)}
\end{equation}

where \(\operatorname{Var}(B)>0\) and \(\operatorname{Cov}(A,B)>0\) are required for a finite positive solution. The corresponding estimate of \(\tilde{p}_t\) is

\begin{equation}\label{eq:30}
\tilde{p}_t^{\mathrm{AF}}=\overline{A}-\frac{\overline{B}}{\tilde{\kappa}^{\mathrm{AF}}}
\end{equation}

where the means, variance, and covariance are calculated across the brain regions.

Note that \(\tilde{\kappa}^{\mathrm{AF}}\) and \(\tilde{p}_t^{\mathrm{AF}}\) can be determined without a priori knowledge of either value. Assuming that \(C_{a}\) and \(\alpha_{t}\) are uniform across brain regions within a subject, systematic errors in their assumed values cancel out in the estimation of \(\tilde{p}_t^{\mathrm{AF}}\) (Eq. \eqref{eq:30}), provided that \(p_{c}\) remains unchanged.

\subsubsection{Regional Linear Regression}\label{regional-linear-regression}

In regional LR, the slope and intercept of the voxelwise relation derived from Eq. \eqref{eq:25} are estimated separately for each region \(i\). For voxel \(j\) in that region, the fitted relationship is

\begin{equation}\label{eq:31}
p_{c,ij}\approx\tilde{p}_{t,i}^{\mathrm{LR}}+\frac{1}{\alpha_t\tilde{\kappa}_i^{\mathrm{LR}}}\left(\frac{\mathrm{CMRO}_2}{V_b}\right)_{ij}
\end{equation}

The intercept estimates the regional homeostatic level \(\tilde{p}_{t,i}^{\mathrm{LR}}\), and the slope yields \(\tilde{\kappa}_i^{\mathrm{LR}}\). Neither parameter is constrained to be the same across regions.

\subsubsection{Estimation of Microvascular Oxygen Transport Properties}\label{estimation-of-microvascular-oxygen-transport-properties}

Once \(\kappa\) has been determined, the relationship between \(\zeta\) and \(P^*\) can be obtained from Eq. \eqref{eq:24} as

\begin{equation}\label{eq:32}
\zeta P^* = \frac{\kappa \bar{r}}{2}
\end{equation}

For a given \(\bar r\), if \(P^*\) is known, \(\zeta\) can be estimated. Conversely, if \(\zeta\) is known, \(P^*\) can be estimated.

Under the resistance model described in Section 2.1.3, if \(P_{\mathrm{wall}}\) is known, the combined intravascular diffusion resistance normalized to the exchange surface area can be derived from Eq. \eqref{eq:20}:

\begin{equation}\label{eq:33}
\frac{1}{\alpha_b D_b g_b}=\frac{1}{\alpha_t}\left(\frac{1}{P^*}-\frac{1}{P_{\mathrm{wall}}}\right)
\end{equation}

With independent estimates of \(\bar r\) and \(\zeta\), Eqs. \eqref{eq:32} and \eqref{eq:33} relate the MRI-derived \(\kappa\) to the combined intravascular diffusion resistance normalized to the exchange surface area.

\subsubsection{Reference Physiological Parameters}\label{reference-physiological-parameters}

\(p_{a}\) was set to 90 mmHg (\hyperlink{ref:85}{Sylvester et al., 2020}), \(p_{50}\) to 27 mmHg, and \(h\) to 2.7 (\hyperlink{ref:91}{Winslow et al., 1978}; \hyperlink{ref:13}{Braumann et al., 1979}; \hyperlink{ref:70}{O'Riordan et al., 1983}; \hyperlink{ref:71}{Oneglia et al., 1984}). Based on Eq. \eqref{eq:7}, \(Y_{a}\) was calculated to be 0.9627. With \(C_{\mathrm{Hb}}\) of 0.15 g/mL, \(\mathcal{B}_{\mathrm{O}_2}\) of 1.39 mL \(\mathrm{O}_2\)/g Hb, \(\alpha_b\) of 3.11 \(\times\) 10\textsuperscript{-5} mL \(\mathrm{O}_2\)/(mL blood\(\cdot\)mmHg), and \(V_m\) of 25.45 L/mol at 37 °C, \(C_{a}\) was calculated to be approximately 8.0 \(\mu\)mol \(\mathrm{O}_2\)/mL (\hyperlink{ref:10}{Bing et al., 2024}; Eq. \eqref{eq:8}).

The reference value of \(\bar r\) was set to 3.0 \(\mu\)m (\hyperlink{ref:15}{Cassot et al., 2006}). The effective red blood cell (RBC) radius (\(r_{\mathrm{RBC}}\)) was set to 0.8\(\bar r\) (\hyperlink{ref:59}{Lücker et al., 2018}), and the discharge hematocrit (\(\mathrm{Hct}_D\)) was set to 0.42 (\hyperlink{ref:60}{Lu et al., 2004}). \(\alpha_{t}\) was set to 1.53 \(\times\) 10\textsuperscript{-3} \(\mu\)mol \(\mathrm{O}_2\)/(mL tissue\(\cdot\)mmHg) (\hyperlink{ref:61}{Mahler et al., 1985}; \hyperlink{ref:23}{Eggleton et al., 2000}; \hyperlink{ref:80}{Secomb et al., 2020}). The reference \(P_{\mathrm{wall}}\) was set to 1.96 \(\times\) 10\textsuperscript{-2} cm/s (\hyperlink{ref:55}{Liu et al., 1994}; \hyperlink{ref:74}{Qiu and Tarbell, 2000}).

For the reference calculation, RBCs and plasma were modeled as two intravascular media in series (\hyperlink{ref:58}{Lücker et al., 2017}). \(D_{\mathrm{RBC}}\) and \(D_{\mathrm{plasma}}\) were set to 950 and 2180 \(\mu\)m\textsuperscript{2}/s, respectively. \(\alpha_{\mathrm{RBC}}\) and \(\alpha_{\mathrm{plasma}}\) were set to 1.328 \(\times\) 10\textsuperscript{-3} and 1.108 \(\times\) 10\textsuperscript{-3} \(\mu\)mol O\textsubscript{2}/(mL\(\cdot\)mmHg), respectively.

The capillary tube hematocrit (\(\mathrm{Hct}_{T}\)) was calculated from \(\mathrm{Hct}_D\) and capillary diameter (d = 2\(\bar r\)) using the empirical relationship describing the Fåhræus effect (\hyperlink{ref:73}{Pries et al., 1990}):

\begin{equation}\label{eq:34}
\mathrm{Hct}_{T} = \mathrm{Hct}_{D}\left\lbrack \mathrm{Hct}_{D} + \left( 1 - \mathrm{Hct}_{D} \right)\left( 1 + 1.7e^{- 0.415d} - 0.6e^{- 0.011d} \right) \right\rbrack
\end{equation}

where d is expressed in \(\mu\)m. The RBC linear density (\(\mu_{\mathrm{LD}}\)) was calculated as (\hyperlink{ref:58}{Lücker et al., 2017})

\begin{equation}\label{eq:35}
\mu_{\mathrm{LD}} = \mathrm{Hct}_{T}\left( \frac{\bar{r}}{r_{\mathrm{RBC}}} \right)^{2}
\end{equation}

Following \hyperlink{ref:58}{Lücker et al. (2017)}, the geometric factors were calculated as

\begin{equation}\label{eq:36}
g_{\mathrm{RBC}} = \frac{4\mu_{\mathrm{LD}}}{\bar{r}},\qquad g_{\mathrm{plasma}} = \frac{\mu_{\mathrm{LD}}}{\bar{r}\ln\left( \bar{r}/r_{\mathrm{RBC}} \right)}
\end{equation}

The geometric factor \(g_b\) is defined such that Eq. \eqref{eq:19} recovers the common diffusivity when all \(D_i\) are equal. For \(i\in\{\mathrm{RBC},\mathrm{plasma}\}\), this gives
\[
\frac{1}{\alpha_b g_b}=\sum_i\frac{1}{\alpha_i g_i}.
\]
For consistency with \(\alpha_{\mathrm{RBC}}\) and \(\alpha_{\mathrm{plasma}}\), \(\alpha_b\) was converted to \(1.222\times10^{-3}\) \(\mu\)mol \(\mathrm{O}_2\)/(mL blood\(\cdot\)mmHg) using \(V_m\). Equating the resistances in Eqs. \eqref{eq:18} and \eqref{eq:19} then yields the weighted harmonic mean

\begin{equation}\label{eq:37}
D_b=\frac{\displaystyle\sum_i(\alpha_i g_i)^{-1}}{\displaystyle\sum_i(\alpha_i D_i g_i)^{-1}}
\end{equation}

The reference physiological parameters are summarized in Table~\ref{tab:1}.

\subsection{Numerical Simulations}\label{numerical-simulations}

\subsubsection{\texorpdfstring{Effects of Blood-Side Parameters on \(p_{c}\)}{Effects of Blood-Side Parameters on p\_\{c\}}}\label{effects-of-blood-side-parameters-on-p_c}

Computer simulations were performed to assess the effects of \(p_{a}\), \(p_{50}\), and \emph{h} on the estimation of \(p_{c}\) with OEF ranging from 0.1 to 0.9. The physiological ranges of \(p_{a}\), \(p_{50}\), and \emph{h} were set to 80--100 mmHg, 25--29 mmHg, and 2.5--2.9, respectively (\hyperlink{ref:85}{Sylvester et al., 2020}; \hyperlink{ref:91}{Winslow et al., 1978}; \hyperlink{ref:13}{Braumann et al., 1979}; \hyperlink{ref:70}{O'Riordan et al., 1983}; \hyperlink{ref:71}{Oneglia et al., 1984}). Each parameter was varied independently while the other two parameters were fixed at their reference values. For each condition, \(C_{\mathrm{Hb},\mathrm{max}}\) was recalibrated to maintain the reference \(C_{a}\) using Eq. \eqref{eq:9} and the corresponding \(Y_a\). The relative error in \(p_{c}\) was calculated as

\begin{equation}\label{eq:38}
\operatorname{Error}(\%) = \,\frac{p_{c}\left( E;\theta_{0} \right) - p_{c}(E;\theta)}{p_{c}(E;\theta)} \times 100
\end{equation}

where \(\theta\) denotes \(p_{a}\), \(p_{50}\), or \emph{h}, \(\theta_{0}\) is its reference value. The error represents the bias introduced by using the reference parameter value when the actual physiological parameter is \(\theta\).

To assess the effects of abnormal physiological conditions, \(p_{a}\) was set to 60 and 300 mmHg (\hyperlink{ref:77}{Robba et al., 2024}). The \(p_{50}\) values of 19, 12, 11, and 70 mmHg were adopted for Hb Chesapeake, Hb Yakima, Hb Syracuse, and Hb Kansas, respectively (\hyperlink{ref:62}{Marengo-Rowe, 2006}). The \emph{h} values of 2.2 and 1.1 were adopted for Hb Brigham and Hb Syracuse, respectively (\hyperlink{ref:65}{Mollan et al., 2012}; \hyperlink{ref:44}{Jensen et al., 1975}).

\subsubsection{Effective Capillary Oxygen Tension Approximation}\label{effective-capillary-oxygen-tension-approximation}

The accuracy of the midpoint approximation for estimating \(p_{c}\) was evaluated using Eq. \eqref{eq:15} as the reference. Assuming that \(p_{c}\) can be approximated from the mean of \(Y_a\) and \(Y_v\), the midpoint capillary oxygen saturation is given by

\begin{equation}\label{eq:39}
Y_{c}^{\mathrm{mid}} = \frac{Y_{a} + Y_{v}}{2} = Y_{a}\left( 1 - \frac{E}{2} \right)
\end{equation}

Then, \(p_{c}\) can be estimated using the inverse Hill equation:

\begin{equation}\label{eq:40}
p_{c}^{\mathrm{mid}}(E) = p_{50}\left( \frac{Y_{c}^{\mathrm{mid}}}{1 - Y_{c}^{\mathrm{mid}}} \right)^{1/h}
\end{equation}

When \(Y_{a}\) is assumed to be 1 (\hyperlink{ref:87}{Vafaee and Gjedde, 2000}), Eq. \eqref{eq:40} can be simplified as

\begin{equation}\label{eq:41}
p_{c}^{\mathrm{cls}}(E) = p_{50}\left( \frac{2}{E} - 1 \right)^{1/h}
\end{equation}

The errors in \(p_{c}\) estimated by the two approximations were calculated as

\begin{equation}\label{eq:42}
\Delta p_{c}^{i}(E) = p_{c}^{i}(E) - p_{c}^{\mathrm{int}}(E)
\end{equation}

where \emph{i} denotes either the midpoint (\emph{mid}) or classical midpoint (\emph{cls}) approximation, and \(p_{c}^{\mathrm{int}}\) is the value obtained using Eq. \eqref{eq:15}. To assess the effects of these errors on \(p_{t}\) estimation, the absolute errors in \(p_{c}\) were divided by a reference \(p_{t}\) of 30 mmHg. The median and maximum absolute relative errors were calculated across all OEF values satisfying \(p_c^{\mathrm{int}}>p_t\).

\subsubsection{Effects of Uncertainties in OEF and the Conductance-to-Flow Ratio}\label{effects-of-uncertainties-in-oef-and-the-conductance-to-flow-ratio}

Computer simulations were performed to assess the effects of errors in OEF and the conductance-to-flow ratio (CFR, defined as \(L_{c}\)/F) on the estimation of \(p_{t}\) under different tissue oxygenation conditions. For a given \(p_{t}\) and OEF, \(L_{c}\)/F was calculated using Eq. \eqref{eq:3}:

\begin{equation}\label{eq:43}
\frac{L_{c}}{F} = \frac{C_{a}E}{p_{c}(E) - p_{t}}
\end{equation}

Relative errors in OEF and CFR were independently varied from \(-\)60\% to +60\% as follows:

\begin{equation}\label{eq:44}
\widehat{E} = E(1 + \delta_{E}),\ \ \widehat{\frac{L_{c}}{F}} = \frac{L_{c}}{F}(1 + \delta_{\mathrm{CFR}})
\end{equation}

where \(\delta_{E}\) and \(\delta_{\mathrm{CFR}}\) denote the relative errors in OEF and CFR, respectively. Then, \(\hat p_t\) was calculated using Eq. \eqref{eq:3}, and the percentage error was calculated as

\begin{equation}\label{eq:45}
\varepsilon_{p_{t}} = 100\,\frac{{\widehat{p}}_{t} - p_{t}}{p_{t}}
\end{equation}

Six \(p_{t}\) values of 5, 10, 20, 30, 40, and 60 mmHg were selected to assess the effects of these errors at different levels of tissue oxygenation. For each \(p_{t}\), OEF varied from 0.1 to 0.9 in increments of 0.005, and only conditions satisfying \(p_c(E)>p_t\) were included. Relative input errors were varied in increments of 0.5\%. Perturbed OEF values were limited to 0.0001--0.999. For each combination of input errors, the median signed relative error in \(p_{t}\) was calculated across all valid OEF values. The combinations yielding median errors within \(\pm\)30\% were identified.

\subsubsection{\texorpdfstring{Effects of Inter-tissue Variations in \(\kappa\)}{Effects of Inter-tissue Variations in Kappa}}\label{effects-of-inter-tissue-variations-in-gamma}

The effects of applying \(\kappa\) calibrated in a reference tissue to a target tissue with a different \(\kappa\) were investigated analytically. Assuming fixed \(\alpha_{t}\) and exact \(E\) and \(F/V_b\) in the target tissue, the relative bias in \(p_{t}\) can be derived from Eq. \eqref{eq:25} as

\begin{equation}\label{eq:46}
\frac{p_{t,\mathrm{bias}}}{p_{t}} = \frac{\widehat{p_{t}} - p_{t}}{p_{t}} = (1 - \frac{\kappa_{\mathrm{target}}}{\kappa_{\mathrm{ref}}})(\frac{p_{c}}{p_{t}} - 1)
\end{equation}

where \(p_{c}\) and \(p_{t}\) are the true values in the target tissue, and \(\kappa_{\mathrm{ref}}\) and \(\kappa_{\mathrm{target}}\) denote the reference and target tissue values of \(\kappa\), respectively.

In the first set of simulations, \(p_{t}\) was fixed at 30 mmHg and OEF was varied from 0.10 to 0.60 in increments of 0.005. In the second set, OEF was fixed at 0.30 and \(p_{t}\) was varied from 5 to 40 mmHg in increments of 0.5 mmHg. In both sets, \(p_{c}\) was calculated using Eq. \eqref{eq:15}, and the relative difference in \(\kappa\), defined as (\(\kappa_{\mathrm{target}}\) \(-\) \(\kappa_{\mathrm{ref}}\))/\(\kappa_{\mathrm{ref}}\), was varied from \(-\)60\% to +60\% in increments of 0.5\%. The relative \(p_{t}\) bias was expressed as a percentage.

\subsection{PennLEAD Imaging Study}\label{pennlead-imaging-study}

The feasibility of the proposed method was evaluated using the publicly available PennLEAD dataset (OpenNeuro ds007116; \hyperlink{ref:63}{Markiewicz et al., 2021}; \hyperlink{ref:81}{Sevchik et al., 2026}), a longitudinal imaging dataset of brain development and executive function that includes participants with typical development, attention-deficit/hyperactivity disorder, and psychosis-spectrum symptoms. The original study was approved by the Institutional Review Boards of the University of Pennsylvania and Children's Hospital of Philadelphia (application 829744). Informed consent was obtained from guardians, and assent was obtained from minors. Only publicly available deidentified data were used in this study.

To minimize age-related variations in CBF, imaging sessions acquired at ages 15.0 to \textless18.0 years were considered, as CBF approaches adult levels during late adolescence (\hyperlink{ref:8}{Biagi et al., 2007}; \hyperlink{ref:79}{Satterthwaite et al., 2014}; \hyperlink{ref:94}{Zhao et al., 2024}). For each participant, the session closest to 18 years of age with complete imaging data and satisfactory quality control (QC) was selected. A total of 57 imaging sessions from 44 participants contained the required \(T_{1}\)-weighted images, pseudocontinuous arterial spin labeling (PCASL) data, calibration images, ASL-context information, and four-echo magnitude and phase images. QQ fitting was successful for 55 sessions from 43 participants. At least 70\% of whole-brain voxels and 60\% of voxels in each of the cortical GM, deep GM, and cerebral WM regions were required to pass the voxelwise QC criteria. A total of 41 participants were included in the final analysis.

\subsubsection{MRI Acquisition}\label{mri-acquisition}

All MRI data were acquired using a 3 T MRI scanner (MAGNETOM Prisma, Siemens Healthineers, Erlangen, Germany) with a 32-channel head coil. \(T_{1}\)-weighted images were acquired with an isotropic spatial resolution of 1 mm. PCASL images were acquired using a background-suppressed 3D stack-of-spirals sequence with a labeling duration of 1500 ms, a post-labeling delay of 1500 ms, an isotropic spatial resolution of 3.8 mm, and 40 label--control pairs. A separate calibration image was also acquired. Multi-echo gradient-echo (MEGRE) images were acquired with an isotropic spatial resolution of 1.5 mm and echo times (TEs) of 7.5, 15.0, 22.5, and 30.0 ms.

\subsubsection{Image Analysis}\label{image-analysis}

CBF maps were calculated from PCASL images (\hyperlink{ref:1}{Alsop et al., 2015}), and partial volume correction was performed using local linear regression with a 5 \(\times\) 5 \(\times\) 1 voxel kernel (\hyperlink{ref:4}{Asllani et al., 2008}). QSM maps were reconstructed from MEGRE images using MEDI+0 (\hyperlink{ref:56}{Liu et al., 2018}). OEF, DBV, the transverse relaxation rate (\(R_2\)), and non-blood susceptibility (\(\chi_{n}\)) maps were obtained using the QQ method (\hyperlink{ref:19}{Cho et al., 2021}). \(Y_a\) used in QQ fitting was calculated using the Hill equation (Eq. \eqref{eq:7}), yielding a value of 0.9627.

To improve the stability of QQ fitting, prior information was incorporated into the estimation of DBV and \(R_2\) (\(R_2=1/T_2\)) (\hyperlink{ref:53}{Lee et al., 2018}; \hyperlink{ref:54}{Lee and Wehrli, 2022}; \hyperlink{ref:57}{Liu et al., 2025}). Based on the central volume theorem (\hyperlink{ref:27}{Fantini et al., 2016}), \(\mathrm{DBV}\) can be estimated from CBF as

\begin{equation}\label{eq:47}
\mathrm{DBV} = \frac{f_{v}\rho F\, \mathrm{MTT}}{6000}
\end{equation}

where \(\rho\) is the tissue density (1.05 g/mL; \hyperlink{ref:6}{Barber et al., 1970}), \emph{F} is CBF in mL/100 g/min, and MTT denotes the mean transit time in seconds. The DBV fraction of CBV (\(f_{v}\)) was assumed to be 0.77 (\hyperlink{ref:2}{An and Lin, 2002}; \hyperlink{ref:39}{Hua et al., 2019}). The lower and upper bounds of the DBV prior were calculated using MTTs of 2 and 6 s, respectively (\hyperlink{ref:42}{Ito et al., 2003}; \hyperlink{ref:40}{Ibaraki et al., 2007}). A quadratic penalty (weight = 10\textsuperscript{-4}, scale = 0.01) was applied when DBV was outside this range, with no penalty within the range. An MTT of 4 s was used to calculate the initial value of DBV. The reference \(R_{2}\) was set to 16 s\(^{-1}\) for all tissues, with a quadratic penalty (weight = 10\textsuperscript{-4}, scale = 5 s\(^{-1}\)). The fitting ranges of \(R_{2}\) and DBV were set to 5--30 s\(^{-1}\) and 0.001--0.20, respectively. The initial \(\chi_n\) was set to zero. The QSM residual was normalized by 0.01 ppm, and its squared value was weighted by 0.025 in the fitting objective. QQ fitting was performed using the Adam optimizer for 1000 epochs, with an initial learning rate of 0.05 and cosine decay to 0.0005.

The CBF maps were registered to the MEGRE images for voxelwise oxygen transport analysis. Voxels were excluded if the fitted parameters reached their fitting bounds, the absolute QSM residual exceeded 0.01 ppm, the root-mean-square magnitude residual exceeded 0.05, or the tissue \(p\mathrm{O}_2\) calculated using the wall-only model was nonfinite.

\subsubsection{Image Processing and Regional Analysis}\label{image-processing-and-regional-analysis}

Anatomical segmentation and rigid image registration were performed using SynthSeg and SynthMorph, respectively, in FreeSurfer (version 8.2.0) (\hyperlink{ref:9}{Billot et al., 2023}; \hyperlink{ref:36}{Hoffmann et al., 2022}, \hyperlink{ref:37}{2024}). Continuous parametric maps were resampled using normalized-support linear interpolation with a support threshold of 0.5. Six regions of interest (ROIs) were selected: cortical gray matter (cGM), thalamus, caudate, putamen, pallidum, and cerebral WM. For each participant, the regional mean and standard deviation (SD) of CBF, DBV, OEF, \(R_{2}\), and \(\chi_{n}\) were calculated from voxels that passed QC in each ROI.

To generate group-averaged parametric maps, individual parametric maps were spatially normalized to the MNI152 template with an isotropic spatial resolution of 2 mm using ANTsPyX (\hyperlink{ref:5}{Avants et al., 2008}). Group averages were calculated for voxels with valid values from at least 75\% of the participants. Individual regional means and group-averaged CBF, DBV, and OEF maps were used for the subsequent oxygen transport analysis.

\subsubsection{Homeostasis-Based Calibration and Regional Regression}\label{homeostasis-based-calibration-and-regional-regression}

For the oxygen transport analysis, the CBV fraction was calculated as \(V_b=\mathrm{DBV}/f_v\). CBF (mL/100 g/min) was converted to tissue-volume-normalized CBF (s\(^{-1}\)) using \(\rho\).

Each of the six ROIs contributed equally to the AF calibration in Eqs. \eqref{eq:28}--\eqref{eq:30}. The group and individual analyses differed in the calculation of \(A_i\) and \(B_i\).

For group AF, \(\mathrm{CMRO}_2\) and \(p_c\) were calculated voxelwise from the group-averaged maps (Eqs. \eqref{eq:1} and \eqref{eq:15}). Within each ROI, the tissue-fraction-weighted means of \(p_c\) and \(\mathrm{CMRO}_2/(\alpha_t V_b)\) provided \(A_i\) and \(B_i\), respectively (Eq. \eqref{eq:27}). The group estimate of \(\tilde{\kappa}^{\mathrm{AF}}\) was then used to reconstruct a voxelwise \(p_t\) map (Eq. \eqref{eq:25}). The same tissue fractions were used to calculate the regional means of the reconstructed \(p_t\).

For individual AF, each participant's regional means of CBF, OEF, and DBV were used to calculate \(A_i=p_c(\overline{E}_i)\) and \(B_i=\overline{F}_i C_a\overline{E}_i/(\alpha_t\overline{V}_{b,i})\), where \(\overline{V}_{b,i}=\overline{\mathrm{DBV}}_i/f_v\). The six pairs of \(A_i\) and \(B_i\) yielded one estimate each of \(\tilde{\kappa}^{\mathrm{AF}}\) and \(\tilde{p}_t^{\mathrm{AF}}\) per participant. The means of these individual estimates were compared with the corresponding group estimates.

Each participant's regional \(p_t\) values were calculated twice using identical \(A_i\) and \(B_i\) values, first with the individual and then with the group estimate of \(\tilde{\kappa}^{\mathrm{AF}}\). Both sets of regional values were plotted relative to the participant's own \(\tilde{p}_t^{\mathrm{AF}}\). The interregional SD (denominator six) and the absolute cGM--WM difference were compared within each participant.

In the LORO analysis, AF was repeated after excluding each ROI in turn. For both individual and group AF, the absolute change in \(\tilde{\kappa}^{\mathrm{AF}}\) was expressed as a percentage of the corresponding six-region estimate. On the group maps, \(p_t\) was also reconstructed voxelwise in the omitted ROI using \(\tilde{\kappa}_{\mathrm{LORO}}^{\mathrm{AF}}\) estimated from the remaining five regions.

Three tissue-fraction-weighted regressions were fitted to the voxels in each ROI of the group maps (Eq. \eqref{eq:31}). Regional LR estimated both slope and intercept independently in each ROI. The other two regressions fixed the slope using either the six-region AF estimate or the corresponding five-region LORO estimate. In each fixed-slope fit, the intercept (\(\tilde{p}_{t,i}^{\mathrm{AF}}\) or \(\tilde{p}_{t,i,\mathrm{LORO}}^{\mathrm{AF}}\)) equals the weighted mean of the reconstructed \(p_t\) in that ROI. The three fits were compared using the coefficient of determination (\(R^2\)) and root-mean-square error (RMSE).

\subsubsection{Estimation of Microvascular Oxygen Transport Properties}\label{estimation-of-microvascular-oxygen-transport-properties-1}

\(P^*\) was calculated using Eq. \eqref{eq:20} with the reference physiological parameters in Table~\ref{tab:1}. \(\zeta\) was estimated according to Eq. \eqref{eq:32} using \(\tilde{\kappa}^{\mathrm{AF}}\) and the reference \(\bar r\). This estimation was performed at both group and individual levels.

\subsubsection{Effects of Oxygen-Transfer Conductance}\label{effects-of-oxygen-transfer-conductance}

To assess the effects of \(L_c\) on tissue \(p\mathrm{O}_2\) estimation, \(p_{t}\) was calculated voxelwise from the group-averaged MRI parameters using Eq. \eqref{eq:3} with six \(L_{c}\) models. \(L_c^{\mathrm{AF}}\), \(L_{c,\mathrm{LORO}}^{\mathrm{AF}}\), and \(L_c^{\mathrm{LR}}\) were calculated using Eq. \eqref{eq:23} with \(\tilde{\kappa}^{\mathrm{AF}}\), \(\tilde{\kappa}_{\mathrm{LORO}}^{\mathrm{AF}}\), and \(\tilde{\kappa}_i^{\mathrm{LR}}\), respectively. \(L_{c,\mathrm{wall\text{-}only}}\) was calculated as \(2\alpha_t P_{\mathrm{wall}}f_c V_b/\bar r\), assuming a capillary fraction of CBV (\(f_c\)) of 0.33 for this comparator (\hyperlink{ref:47}{Stefanovic et al., 2008}).

Two constant \(L_{c}\) values of 20.21 and 4.4 \(\mu\)mol \(\mathrm{O}_2\)/(100 g\(\cdot\)min\(\cdot\)mmHg), derived from \hyperlink{ref:80}{Secomb et al.}~(2020) and \hyperlink{ref:87}{Vafaee and Gjedde (2000)}, respectively, were also used.

The tissue-fraction-weighted regional means and spatial SDs of \(p_{t}\) were compared among the six models. All other parameters were kept unchanged. The value from \hyperlink{ref:80}{Secomb et al.}~was converted using \(V_m=25.45\) L/mol and \(\rho=1.05\) g/mL.

\subsubsection{Statistical Analysis}\label{statistical-analysis}

Differences in CBF, \(R_{2}\), DBV, OEF, and \(\chi_{n}\) among the six ROIs were evaluated using repeated-measures analysis of variance (ANOVA). The Holm method was used to correct multiple comparisons across the five parameters. An adjusted \emph{p}-value of less than 0.05 was considered statistically significant.

The ANOVA comparisons were based on the regional mean values of individual participants. Individual-level AF results were summarized using the mean, SD, median, and range.

\subsection{AI-assisted research implementation}\label{ai-assisted-research-implementation}

ChatGPT (OpenAI; multiple model versions, including GPT-5.6, GPT-6.2, and GPT-6.3) was used to assist with literature retrieval, examination of the consistency of author-developed physical models and assumptions, and mathematical derivations following author-defined conditions. Numerical simulation, image analysis, and figure preparation were supported by AI-assisted programming according to author-defined methods and specifications. The mathematical derivations, computational implementations, and numerical outputs were reviewed and verified by the authors. All figures were produced using conventional computational plotting and graphical tools under the authors' direction. No AI-generated imagery was included in this manuscript.

\section{RESULTS}\label{results}

\subsection{Numerical Simulations}\label{numerical-simulations-1}

\subsubsection{\texorpdfstring{Effects of Blood-Side Parameters on \(p_{c}\)}{Effects of Blood-Side Parameters on p\_\{c\}}}\label{effects-of-blood-side-parameters-on-p_c-1}

Figure~\ref{fig:2} shows the effect of \(p_{a}\), \(p_{50}\), and \emph{h} on the estimation of \(p_{c}\). For OEF ranging from 0.1 to 0.9, the maximum absolute errors were 6.1\%, 7.3\%, and 2.5\% for \(p_{a}\), \(p_{50}\), and \emph{h} within their physiological ranges, respectively. At OEF = 0.4, the relative errors were +12.4\% and \(-\)7.9\% for \(p_{a}\) values of 60 and 300 mmHg, respectively. The relative errors due to variations in \(p_{50}\) were +35.4\%, +108.9\%, +127.3\%, and \(-\)41.0\% for Hb Chesapeake, Hb Yakima, Hb Syracuse, and Hb Kansas, respectively. The relative errors due to variations in \emph{h} were \(-\)3.2\% and +2.0\% for Hb Brigham and Hb Syracuse, respectively.

\subsubsection{Effective Capillary Oxygen Tension Approximation}\label{effective-capillary-oxygen-tension-approximation-1}

Figure~\ref{fig:3} shows the \(p_{c}\) values obtained using the three methods and the errors in the two approximations. The errors in \(p_{c}^{\mathrm{mid}}\) ranged from \(-\)1.0 to +2.2 mmHg, with zero errors at approximately OEF = 0.62. The errors in \(p_{c}^{\mathrm{cls}}\) ranged from +1.5 to +14.6 mmHg. At \(p_{t}\) = 30 mmHg, the median absolute relative errors in \(p_{t}\) were 2.4\% and 6.5\% for the midpoint and classical midpoint approximations, respectively, with maximum errors of 3.3\% and 48.7\%.

\subsubsection{Effects of Uncertainties in OEF and CFR}\label{effects-of-uncertainties-in-oef-and-cfr}

Figure~\ref{fig:4} shows the effects of errors in OEF and CFR on the estimation of \(p_{t}\) at different levels of tissue oxygenation. The percentages of error combinations yielding median relative errors in \(p_{t}\) within \(\pm\)30\% were 4.8\%, 10.4\%, 25.8\%, 47.9\%, 69.9\%, and 100\% at \(p_{t}\) = 5, 10, 20, 30, 40, and 60 mmHg, respectively. In the absence of errors in CFR, the acceptable error ranges in OEF were \(-\)2.8\% to +2.8\%, \(-\)6.2\% to +6.3\%, and \(-\)15.4\% to +15.6\% at \(p_{t}\) = 5, 10, and 20 mmHg, respectively. In the absence of errors in OEF, the corresponding error ranges in CFR were \(-\)4.2\% to +4.6\%, \(-\)9.4\% to +11.6\%, and \(-\)24.1\% to +46.5\%, respectively. The acceptable error ranges were consistently narrower for OEF than for CFR at these tissue oxygen tensions. An increase in OEF decreased the estimated \(p_{t}\), whereas an increase in CFR increased it. Relative errors in the same direction therefore partially compensated for each other.

\subsubsection{\texorpdfstring{Effects of Inter-tissue Variations in \(\kappa\)}{Effects of Inter-tissue Variations in Kappa}}\label{effects-of-inter-tissue-variations-in-gamma-1}

Figure~\ref{fig:5} shows the relative bias in \(p_{t}\) caused by inter-tissue differences in \(\kappa\). At \(p_{t}\) = 30 mmHg, the magnitude of the bias decreased with increasing OEF. At OEF = 0.30, \(p_{c}\) was 48.09 mmHg, and the magnitude of the relative bias increased as \(p_{t}\) decreased. For a 10\% higher \(\kappa_{\mathrm{target}}\) than \(\kappa_{\mathrm{ref}}\), the relative biases were \(-\)2.0\%, \(-\)6.0\%, \(-\)14.0\%, \(-\)38.1\%, and \(-\)86.2\% at \(p_{t}\) = 40, 30, 20, 10, and 5 mmHg, respectively. A lower \(\kappa_{\mathrm{target}}\) yielded positive biases of the same magnitudes.

\subsection{PennLEAD Imaging Study}\label{pennlead-imaging-study-1}

\subsubsection{Cohort Composition and Quality Control}\label{cohort-composition-and-quality-control}

A total of 41 participants (21 males; mean age \(\pm\) SD, 16.28 \(\pm\) 0.93 years; range, 15.05--17.98 years) were included in the final analysis. The percentage of whole-brain voxels passing QC was 85.6 \(\pm\) 5.7\% (range, 71.1--96.8\%). All imaging sessions included met the regional QC criteria.

\subsubsection{Regional MRI Parameters}\label{regional-mri-parameters}

Regional means and intersubject SDs of MRI-derived parameters are summarized in Table~\ref{tab:2}. Compared with WM, cGM exhibited higher CBF and DBV, lower \(R_{2}\), and similar OEF. The highest \(R_{2}\), DBV, OEF, and \(\chi_{n}\) values were observed in the pallidum. No fitted gray- or white-matter voxel reached an \(R_{2}\) hard boundary; mean DBV hard-boundary fractions were 0.010\% and 0.023\%, respectively. Significant regional differences were observed for all five MRI-derived parameters (all Holm-adjusted p-values \(\leq\) 3.68 \(\times\) 10\textsuperscript{-84}; Table~\ref{tab:3}).

\subsubsection{Group-Level Autofocusing}\label{group-level-autofocusing}

Despite substantial regional differences in CBF, DBV, and OEF (Tables~\ref{tab:2} and \ref{tab:3}), the six \(p_{t,i}\) curves showed the least dispersion at \(\tilde{\kappa}^{\mathrm{AF}}=28.47\) s\(^{-1}\) (Figure~\ref{fig:6}). At this value, \(\tilde{p}_t^{\mathrm{AF}}\) was 26.78 mmHg and the interregional SD was 0.131 mmHg. After voxelwise reconstruction, the six regional means ranged from 26.57 to 26.98 mmHg and averaged 26.78 mmHg.

\subsubsection{Microvascular Oxygen Transport Properties}\label{microvascular-oxygen-transport-properties}

The reference model yielded \(g_b=0.3473\) \(\mu\mathrm{m}^{-1}\), \(D_b=1341.10\) \(\mu\mathrm{m}^2/\mathrm{s}\), and \(P^*=0.01284\) cm/s using the parameters in Table~\ref{tab:1}. The group AF estimate gave \(\zeta=0.3327\) (Table~\ref{tab:4}).

\subsubsection{Individual-Level Autofocusing}\label{individual-level-autofocusing}

Individual-level AF yielded finite positive \(\tilde{\kappa}^{\mathrm{AF}}\) estimates in all 41 participants. The across-participant means of \(\tilde{\kappa}^{\mathrm{AF}}\) and \(\tilde{p}_t^{\mathrm{AF}}\) were 27.80 \(\pm\) 5.15 s\(^{-1}\) and 26.27 \(\pm\) 2.44 mmHg, respectively. The corresponding estimate of \(\zeta\) was \(0.3249\pm0.0602\) (Table~\ref{tab:5}).

Figure~\ref{fig:7}(a,b) shows the deviations of the six regional \(p_t\) values from each participant's \(\tilde{p}_t^{\mathrm{AF}}\). The interregional SD was lower with individual AF than with fixed group calibration in all 41 participants (Figure~\ref{fig:7}(c)). The mean SD decreased from 0.487 to 0.302 mmHg, whereas the mean absolute cGM--WM difference changed only from 0.236 to 0.234 mmHg.

Omitting the pallidum produced the largest absolute percentage change in \(\tilde{\kappa}^{\mathrm{AF}}\) in 38 of 41 participants (Figure~\ref{fig:7}(d)). The median change was 9.56\% across participants, compared with 3.08\% in the group analysis.

\subsubsection{Regional Linear Regression}\label{regional-linear-regression-1}

Figure~\ref{fig:8} shows the relationships between \(p_{c}\) and \(\mathrm{CMRO}_2/V_b\) in the six ROIs. The results of the three calibration methods are summarized in Table~\ref{tab:6}. Independent LR yielded \(\tilde{\kappa}_i^{\mathrm{LR}}\) values ranging from 26.02 to 32.70 s\(^{-1}\) and \(\tilde{p}_{t,i}^{\mathrm{LR}}\) values ranging from 25.65 to 29.38 mmHg. The \(R^2\) values ranged from 0.793 to 0.908.

With the slope fixed using \(\tilde{\kappa}^{\mathrm{AF}}\), the \(R^2\) values ranged from 0.789 to 0.908. The RMSEs were 0.580--0.812 mmHg, compared with 0.580--0.784 mmHg for independent LR. The goodness of fit was similar between the two approaches in all six ROIs.

The \(\tilde{\kappa}_{\mathrm{LORO}}^{\mathrm{AF}}\) estimates and corresponding held-out regional intercepts \(\tilde{p}_{t,i,\mathrm{LORO}}^{\mathrm{AF}}\) ranged from 28.27 to 29.35 s\(^{-1}\) and from 26.53 to 27.06 mmHg, respectively. The corresponding ranges of \(R^2\) and RMSE were 0.788--0.908 and 0.580--0.832 mmHg. The differences between the reconstructed regional mean \(p_t\) values obtained with and without LORO were less than 0.34 mmHg in all six ROIs (Figure~\ref{fig:8}(g)).

\subsubsection{Tissue Oxygen Tension Mapping}\label{tissue-oxygen-tension-mapping}

Figure~\ref{fig:9} shows the group-averaged CBF, DBV, and OEF maps and the corresponding \(p_{t}\) maps reconstructed using \(\tilde{\kappa}^{\mathrm{AF}}\). Clear gray--white matter contrast was observed in CBF and DBV, and relatively high OEF values were observed in the pallidum. Despite these regional differences, the reconstructed \(p_{t}\) maps showed relatively uniform oxygen tension across the brain regions.

\subsubsection{Effects of Oxygen-Transfer Conductance}\label{effects-of-oxygen-transfer-conductance-1}

Figure~\ref{fig:10} compares the regional means and spatial SDs of \(p_t\) obtained with six models of \(L_c\). AF and AF with LORO yielded similar regional means (26.57--26.98 and 26.53--27.06 mmHg, respectively) and spatial SDs (0.58--0.81 and 0.58--0.83 mmHg). Regional LR yielded a wider range of means (25.65--29.38 mmHg) with similar spatial SDs (0.58--0.78 mmHg). For the wall-only model, the regional means ranged from 30.58 to 33.61 mmHg and the spatial SDs from 0.73 to 1.25 mmHg.

The two constant \(L_c\) models yielded larger spatial SDs. With \(L_{c,\mathrm{Secomb}}\), regional means ranged from 29.35 to 41.32 mmHg and spatial SDs from 2.57 to 3.80 mmHg. With \(L_{c,\mathrm{Vafaee}}\), the corresponding ranges were \(-1.97\) to 21.30 mmHg and 5.78 to 8.25 mmHg. The negative estimate occurred in the pallidum.

\section{DISCUSSION}\label{discussion}

\subsection{Principal findings}\label{principal-findings}

The six brain regions differed substantially in CBF, DBV, and OEF. Despite these differences, the regional estimates of \(p_t\) converged near 26.78 mmHg at a common \(\kappa\) of 28.47 s\(^{-1}\) (Figure~\ref{fig:6}). Both values were estimated from the regional MRI measurements without specifying a reference tissue oxygen tension.

The relation between oxygen consumption and blood volume helps explain the small regional differences in \(p_t\). At a common \(\kappa\), \(L_c\) is proportional to \(V_b\) (Eq. \eqref{eq:23}). An increase in oxygen consumption accompanied by a proportional increase in blood volume therefore leaves the pressure drop from blood to tissue unchanged. When \(p_c\) differs among regions, a similar \(p_t\) requires a corresponding difference in this pressure drop (Eq. \eqref{eq:3}).

AF minimizes the dispersion of the regional estimates by design. Regional LR provided a complementary assessment because the slope and intercept were estimated separately in each ROI (Figure~\ref{fig:8}, Table~\ref{tab:6}). The regional intercepts ranged from 25.65 to 29.38 mmHg. Fixing the slope at the value obtained by group AF changed \(R^2\) by less than 0.02 in each ROI. In the group LORO analysis, the reconstructed mean \(p_t\) of each omitted region differed by less than 0.34 mmHg from its six-region estimate. These results support the use of a common \(\kappa\) across the normal regions examined.

\subsection{Numerical Simulations}\label{numerical-simulations-2}

Because \(p_t=p_c-\Delta p\), a given absolute error in either term accounts for a larger fraction of \(p_t\) as oxygen tension falls. Under normal physiological conditions, fixing the blood-side parameters introduced relatively small errors in \(p_c\) (Figure~\ref{fig:2}). Abnormal arterial oxygenation or changes in hemoglobin affinity may require patient-specific values. Both midpoint approximations performed well at physiological OEF, but the classical approximation overestimated \(p_c\) at low OEF (Figure~\ref{fig:3}).

As \(p_t\) fell, the tolerable errors in OEF and CFR narrowed, particularly for OEF (Figure~\ref{fig:4}). Overestimating OEF lowers \(p_c\) and increases \(\Delta p\), both lowering \(p_t\). Overestimating CFR reduces \(\Delta p\) and raises \(p_t\). Errors in the same direction can therefore partially cancel.

A mismatch in \(\kappa\) between reference and target tissues introduces a systematic bias (Figure~\ref{fig:5}). The factor \(p_c/p_t-1\) in Eq. \eqref{eq:46} amplifies the relative bias at low \(p_t\), making the choice of reference tissue particularly important in hypoxia.

\subsection{MRI-Derived Physiological Parameters}\label{mri-derived-physiological-parameters}

CBF decreases during adolescence and approaches adult levels in late adolescence (\hyperlink{ref:8}{Biagi et al., 2007}; \hyperlink{ref:79}{Satterthwaite et al., 2014}; \hyperlink{ref:94}{Zhao et al., 2024}). The CBF values obtained in this study were consistent with those reported for this age range. The estimated \(R_{2}\) values in cGM and WM (14.96 and 18.45 s\(^{-1}\)) agreed with reported values at 3 T (14.4 and 18.0 s\(^{-1}\); \hyperlink{ref:29}{Gelman et al., 1999}). DBV values (2.81\% and 1.76\%) were consistent with previous qBOLD measurements (\hyperlink{ref:53}{Lee et al., 2018}; \hyperlink{ref:54}{Lee and Wehrli, 2022}), and OEF values were within reported MRI and PET ranges (\hyperlink{ref:19}{Cho et al., 2021}; \hyperlink{ref:25}{Engle et al., 2024}). Despite using the same reference \(R_{2}\) and MTT range for all brain regions in QQ fitting, the estimated \(R_{2}\) and DBV values exhibited gray--white matter differences consistent with previous studies. The pallidum exhibited the highest \(R_{2}\), DBV, OEF, and \(\chi_{n}\). Its \(R_{2}\) (24.20 s\(^{-1}\)) was close to the reported value of 25.8 s\(^{-1}\) (\hyperlink{ref:29}{Gelman et al., 1999}).

\subsection{Tissue Oxygen Homeostasis}\label{tissue-oxygen-homeostasis}

The homeostatic reference level of 26.78 mmHg falls within the reported normal range of 25--40 mmHg (\hyperlink{ref:43}{Jeffcote et al., 2024}) and is close to invasive measurements at different depths (\hyperlink{ref:22}{Dings et al., 1998}) and in frontal WM (\hyperlink{ref:72}{Pennings et al., 2008}). Across species, reported mean \(p_t\) values also cluster between 27.5 and 30.3 mmHg despite three- to fourfold differences in \(\mathrm{CMRO}_2\) (\hyperlink{ref:34}{Herculano-Houzel and Rothman, 2022}).

The direction of the GM--WM difference varies across animal studies (\hyperlink{ref:28}{Feng et al., 1988}; \hyperlink{ref:93}{Xi, 1991}), possibly with sampling depth, probe characteristics, and physiological conditions (\hyperlink{ref:22}{Dings et al., 1998}; \hyperlink{ref:21}{Dengler et al., 2011}). GM and WM showed similar \textsuperscript{18}F-FMISO uptake at 4 hours (\hyperlink{ref:51}{Kobayashi et al., 2020}). A three-dimensional transport model likewise predicted nearly identical \(p_t\) in GM and WM (\hyperlink{ref:10}{Bing et al., 2024}). In the present study, the mean absolute cGM--WM difference was 0.234 mmHg with individual calibration and 0.236 mmHg with group calibration (Figure~\ref{fig:7}).

The hypothesis of a common \(\kappa\) applies to regions within an individual. The means of the individual estimates of \(\tilde{\kappa}\) and \(\tilde{p}_t\) were 2.4\% and 1.9\% below the group estimates, respectively. Despite this agreement, individual calibration reduced the mean interregional SD by 38\% relative to fixed group calibration. The effect of calibration was therefore more apparent across all six regions than in the cGM--WM comparison alone.

The pallidum had the highest OEF and DBV, with CBF similar to that of WM (Table~\ref{tab:2}). Its high OEF lowered \(p_c\), while its large blood volume relative to oxygen consumption reduced the pressure drop to the tissue. These effects partly offset each other, yielding a \(p_t\) close to that of the other regions (Figure~\ref{fig:9}).

The same combination of physiological parameters gave the pallidum a low \(B_i\). According to Eq. \eqref{eq:26}, the slope of \(p_{t,i}\) with respect to \(1/\kappa\) is \(-B_i\). The pallidal curve was flatter than those of the other regions in this representation, giving the pallidum considerable leverage in estimating \(\kappa\). Omitting the pallidum changed \(\tilde{\kappa}^{\mathrm{AF}}\) by a median of 9.56\% in individuals and by 3.08\% in the group analysis (Figure~\ref{fig:7}). The smaller effect in the group analysis may reflect reduced variability after averaging. These findings support inclusion of the pallidum in individual calibration.

Regional similarities in blood--brain barrier properties (\hyperlink{ref:11}{Blanchette et al., 2025}) and comparable GM and WM water exchange rates (\hyperlink{ref:83}{Shao et al., 2023}) lend indirect support to a common \(\kappa\) assuming similar vascular geometry. The reference geometry uses capillary dimensions, yet arterioles also supply oxygen (\hyperlink{ref:78}{Sakadžić et al., 2014}). Resolving the contributions of these compartments would help constrain \(\bar r\) and \(\zeta\), both needed to infer \(P^*\) from \(\kappa\) (Eq. \eqref{eq:32}).

\subsection{Microvascular Oxygen Transport Properties}\label{microvascular-oxygen-transport-properties-1}

AF estimates \(\tilde{\kappa}\) without specifying \(P^*\), \(\bar r\), or \(\zeta\). With the reference radius and the intravascular and wall resistances of the reference model (\hyperlink{ref:58}{Lücker et al., 2017}), Eqs. \eqref{eq:20} and \eqref{eq:32} yielded \(\zeta=0.3327\) for the group and \(0.3249\pm0.0602\) across individuals. Thus, approximately one-third of CBV was estimated to participate in oxygen exchange. The anatomical capillary fraction \(f_c=0.33\) was specified only for the wall-only model. The numerical agreement between these fractions leaves the vascular composition of the effective exchange volume unresolved.

The wall-only model treated the entire capillary volume as participating in oxygen exchange and omitted intravascular diffusion resistance. With \(f_c\) close to the estimated \(\zeta\), the ratio \(L_{c,\mathrm{wall\text{-}only}}/L_c^{\mathrm{AF}}=(P_{\mathrm{wall}}/P^*)(f_c/\zeta)\) was 1.51, driven mainly by the permeability ratio. The corresponding six-region mean \(p_t\) was 32.64 mmHg, compared with 26.78 mmHg for AF (Figure~\ref{fig:10}).

\subsection{Physiological and Pathophysiological Implications}\label{physiological-and-pathophysiological-implications}

A constant \(L_c\) makes \(\Delta p\) proportional to \(\mathrm{CMRO}_2\), ignoring regional differences in vascular volume, geometry, and permeability. This increased both interregional and within-region variation in \(p_t\) (Figure~\ref{fig:10}).

Whether pathological tissue shares the \(\kappa\) of normal reference regions remains to be tested. If \(\zeta\) remains relatively stable, changes in \(\kappa\) would primarily reflect changes in \(2P^*/\bar r\) (Eq. \eqref{eq:24}). Independent estimates of oxygen exchange in lesions could therefore reduce systematic errors under hypoxia (Figure~\ref{fig:5}).

By the central volume theorem, \(V_b/F\) equals MTT. Equations \eqref{eq:23} and \eqref{eq:24} thus give \(\mathrm{CFR}=2\alpha_t P^*\zeta\,\mathrm{MTT}/\bar r\), consistent with flow-diffusion models (\hyperlink{ref:18}{Chiarelli et al., 2022}). At fixed OEF and blood-side parameters, lower \(P^*\), shorter MTT, or larger \(\bar r\) can each lower \(p_t\).

Elevated OEF has been associated with increased stroke risk in carotid artery occlusion (\hyperlink{ref:32}{Grubb et al., 1998}). Yet \textsuperscript{18}F-FMISO PET detected hypoxia after traumatic brain injury despite a median OEF of 0.38 (\hyperlink{ref:89}{Veenith et al., 2016}), within the normal range (\hyperlink{ref:25}{Engle et al., 2024}). Several mechanisms could impair oxygen exchange at normal OEF. Endothelial swelling and perivascular edema after traumatic brain injury may reduce \(P^*\) (\hyperlink{ref:64}{Menon et al., 2004}). Microvascular shunting under elevated intracranial pressure may shorten capillary transit time (\hyperlink{ref:12}{Bragin et al., 2011}). Larger vessels, observed in highly proliferative glioblastomas (\hyperlink{ref:20}{Cribaro et al., 2021}), provide less exchange surface per unit vascular volume. Conversely, reduced vessel caliber after vascular normalization has been associated with less tumor hypoxia (\hyperlink{ref:90}{Winkler et al., 2004}). Because these changes can reinforce or offset one another, interpreting OEF alongside CFR may help explain why the relationship between OEF and hypoxia varies across diseases and treatments.

\subsection{Limitations and Future Directions}\label{limitations-and-future-directions}

The narrow age range of the PennLEAD cohort (15--17 years) limited the assessment of age-related differences in \(\tilde{p}_t\). The group and individual analyses also differed in the order of averaging. Group AF used the regional average of voxelwise \(p_c\), whereas individual AF used \(p_c\) calculated from regional mean OEF. These quantities may differ because \(p_c(E)\) is nonlinear. The paired comparison in Figure~\ref{fig:7} used identical regional inputs for both calibrations. Individual voxelwise reconstruction would allow direct assessment of the effect of averaging.

The model represents \(p_t\) as an effective perivascular oxygen tension. Its precise location along the oxygen gradient and its correspondence to the homeostatic reference level \(\tilde{p}_t\) could not be determined from the MRI data. Direct measurements under normoxic and hypoxic conditions are needed to assess quantitative accuracy.

Single-delay PCASL did not correct for arterial transit time. Partial volume effects and registration errors may also affect CBF. The limited echo count constrained QQ estimation of OEF and DBV. Separating blood from non-blood susceptibility is particularly challenging in iron-rich regions (\hyperlink{ref:95}{Zhuang et al., 2026}). Multi-delay PCASL (\hyperlink{ref:92}{Woods et al., 2024}) and additional MEGRE echoes (\hyperlink{ref:75}{Qiu et al., 2026}) could improve these estimates. Asymmetric spin echo imaging offers another approach to OEF estimation (\hyperlink{ref:3}{An and Lin, 2003}), where accuracy is especially important under hypoxia.

In lesions, the aim is to estimate \(p_t\) even when it differs from the normal reference level. The key question is whether the reference \(\kappa\) can be used to calculate \(L_c\) in the lesion. Independent measurements of vascular geometry and exchange could help address this question. Water-exchange ASL could estimate capillary transit time (\hyperlink{ref:83}{Shao et al., 2023}), while independent CBV and DBV measurements could help identify participating vascular compartments. Vessel size imaging (\hyperlink{ref:17}{Chakhoyan et al., 2019}; \hyperlink{ref:24}{Emblem et al., 2014}; \hyperlink{ref:50}{Kiselev et al., 2005}) could constrain vascular radius and, with vascular volume, exchange surface area.

Water-exchange ASL and DCE-MRI provide complementary permeability information. Prior studies have related water and gadolinium permeability in MRI (\hyperlink{ref:82}{Shao et al., 2020}) and measured water and oxygen permeability--surface area products in awake dogs (\hyperlink{ref:48}{Kassissia et al., 1995}). Inferring \(P^*\) from either MRI technique requires quantifying how its measured permeability--surface area product relates to that of oxygen.

\section{CONCLUSIONS}\label{conclusions}

We developed an oxygen transport framework for estimating brain tissue oxygen tension from perfusion and susceptibility MRI. Regional differences in blood flow, blood volume, and oxygen extraction allowed AF to estimate both the shared oxygen transport parameter and the homeostatic tissue oxygen tension without assigning either value in advance. In the group analysis, regional LR and AF with LORO supported the use of a common \(\kappa\) across the six normal brain regions. Individual calibration improved agreement across the six regions, with the pallidum exerting the greatest influence in 38 of 41 participants. The small difference in \(p_t\) between cGM and WM persisted under both individual and group calibration. Whether \(\kappa\) estimated in normal tissue also applies to lesions remains to be determined.

\section*{Acknowledgments}

The authors thank the PennLEAD research team for making their imaging dataset publicly available through OpenNeuro.

\textbf{Declaration of generative AI use}

The authors formulated the research questions, established the scientific arguments based on their evaluation of the literature, developed the theoretical framework and physical models, and determined the mathematical, computational, and experimental approaches used in this study.

ChatGPT (OpenAI; multiple model versions, including GPT-5.6, GPT-6.2, and GPT-6.3) was used to assist with literature retrieval, examination of the consistency of scientific arguments and model assumptions, author-directed mathematical derivations, numerical computations, and code development. Computational analyses and scientific figures were implemented with AI assistance according to author-defined methods, specifications, and quality control criteria. The tool was also used to assist with manuscript preparation and language editing.

The authors examined the mathematical and physical validity of the AI-assisted derivations, evaluated the computational outputs, interpreted the scientific results, and determined the final content of the manuscript. All scientific decisions and conclusions remained under the authors' control. The authors take full responsibility for the scientific content, originality, accuracy, and integrity of this work.

\textbf{CONFLICT OF INTEREST}

The authors declare no conflicts of interest.

\textbf{FUNDING}

This research received no specific grant from any funding agency in the public, commercial, or not-for-profit sectors.

\textbf{DATA AVAILABILITY STATEMENT}

The imaging data used in this study are publicly available through OpenNeuro (PennLEAD dataset, accession number ds007116; \url{https://doi.org/10.18112/openneuro.ds007116}). The analysis code is available from the corresponding author upon reasonable request.
\input{references}
\input{figures}
\input{tables}
\end{document}

%% file: references.tex
\section*{References}
\small
\noindent\hangindent=1.5em\hangafter=1 \hypertarget{ref:1}{}Alsop DC, Detre JA, Golay X, et al. Recommended implementation of
  arterial spin-labeled perfusion MRI for clinical applications: a
  consensus of the ISMRM Perfusion Study Group and the European
  Consortium for ASL in Dementia. Magn Reson Med. 2015;73(1):102--116.
  doi: \href{https://doi.org/10.1002/mrm.25197}{\nolinkurl{10.1002/mrm.25197}}.\par

\noindent\hangindent=1.5em\hangafter=1 \hypertarget{ref:2}{}An H, Lin W. Cerebral venous and arterial blood volumes can be
  estimated separately in humans using magnetic resonance imaging. Magn
  Reson Med. 2002;48(4):583--588. doi: \href{https://doi.org/10.1002/mrm.10257}{\nolinkurl{10.1002/mrm.10257}}.\par

\noindent\hangindent=1.5em\hangafter=1 \hypertarget{ref:3}{}An H, Lin W. Impact of intravascular signal on quantitative measures
  of cerebral oxygen extraction and blood volume under normo- and
  hypercapnic conditions using an asymmetric spin echo approach. Magn
  Reson Med. 2003;50(4):708--716. doi: \href{https://doi.org/10.1002/mrm.10576}{\nolinkurl{10.1002/mrm.10576}}.\par

\noindent\hangindent=1.5em\hangafter=1 \hypertarget{ref:4}{}Asllani I, Borogovac A, Brown TR. Regression algorithm correcting for
  partial volume effects in arterial spin labeling MRI. Magn Reson Med.
  2008;60(6):1362--1371. doi: \href{https://doi.org/10.1002/mrm.21670}{\nolinkurl{10.1002/mrm.21670}}.\par

\noindent\hangindent=1.5em\hangafter=1 \hypertarget{ref:5}{}Avants BB, Epstein CL, Grossman M, Gee JC. Symmetric diffeomorphic
  image registration with cross-correlation: evaluating automated
  labeling of elderly and neurodegenerative brain. Med Image Anal.
  2008;12(1):26--41. doi: \href{https://doi.org/10.1016/j.media.2007.06.004}{\nolinkurl{10.1016/j.media.2007.06.004}}.\par

\noindent\hangindent=1.5em\hangafter=1 \hypertarget{ref:6}{}Barber TW, Brockway JA, Higgins LS. The density of tissues in and
  about the head. Acta Neurol Scand. 1970;46(1):85--92.
  doi: \href{https://doi.org/10.1111/j.1600-0404.1970.tb05606.x}{\nolinkurl{10.1111/j.1600-0404.1970.tb05606.x}}.\par

\noindent\hangindent=1.5em\hangafter=1 \hypertarget{ref:8}{}Biagi L, Abbruzzese A, Bianchi MC, Alsop DC, Del Guerra A, Tosetti M.
  Age dependence of cerebral perfusion assessed by magnetic resonance
  continuous arterial spin labeling. J Magn Reson Imaging.
  2007;25(4):696--702. doi: \href{https://doi.org/10.1002/jmri.20839}{\nolinkurl{10.1002/jmri.20839}}.\par

\noindent\hangindent=1.5em\hangafter=1 \hypertarget{ref:9}{}Billot B, Greve DN, Puonti O, et al. SynthSeg: segmentation of brain
  MRI scans of any contrast and resolution without retraining. Med Image
  Anal. 2023;86:102789. doi: \href{https://doi.org/10.1016/j.media.2023.102789}{\nolinkurl{10.1016/j.media.2023.102789}}.\par

\noindent\hangindent=1.5em\hangafter=1 \hypertarget{ref:10}{}Bing Y, Józsa TI, Payne SJ. Parameter quantification for oxygen
  transport in the human brain. Comput Methods Programs Biomed.
  2024;257:108433. doi: \href{https://doi.org/10.1016/j.cmpb.2024.108433}{\nolinkurl{10.1016/j.cmpb.2024.108433}}.\par

\noindent\hangindent=1.5em\hangafter=1 \hypertarget{ref:11}{}Blanchette M, Bajc K, Gastfriend BD, et al. Regional heterogeneity of
  the blood-brain barrier. Nat Commun. 2025;16(1):7332.
  doi: \href{https://doi.org/10.1038/s41467-025-61841-8}{\nolinkurl{10.1038/s41467-025-61841-8}}.\par

\noindent\hangindent=1.5em\hangafter=1 \hypertarget{ref:12}{}Bragin DE, Bush RC, Müller WS, Nemoto EM. High intracranial pressure
  effects on cerebral cortical microvascular flow in rats. J
  Neurotrauma. 2011;28(5):775--785. doi: \href{https://doi.org/10.1089/neu.2010.1692}{\nolinkurl{10.1089/neu.2010.1692}}.\par

\noindent\hangindent=1.5em\hangafter=1 \hypertarget{ref:13}{}Braumann KM, Böning D, Trost F. Oxygen dissociation curves in trained
  and untrained subjects. Eur J Appl Physiol Occup Physiol.
  1979;42(1):51--60. doi: \href{https://doi.org/10.1007/BF00421104}{\nolinkurl{10.1007/BF00421104}}.\par

\noindent\hangindent=1.5em\hangafter=1 \hypertarget{ref:14}{}Buxton RB. Thermodynamic limitations on brain oxygen metabolism:
  physiological implications. \emph{J Physiol.} 2024;602(4):683--712.
  doi:
  \href{https://doi.org/10.1113/JP284358?utm_source=chatgpt.com}{10.1113/JP284358}\par

\noindent\hangindent=1.5em\hangafter=1 \hypertarget{ref:15}{}Cassot F, Lauwers F, Fouard C, Prohaska S, Lauwers-Cances V. A novel
  three-dimensional computer-assisted method for a quantitative study of
  microvascular networks of the human cerebral cortex. Microcirculation.
  2006;13(1):1--18. doi: \href{https://doi.org/10.1080/10739680500383407}{\nolinkurl{10.1080/10739680500383407}}.\par

\noindent\hangindent=1.5em\hangafter=1 \hypertarget{ref:16}{}Chakhoyan A, Guillamo JS, Collet S, et al. FMISO-PET-derived brain
  oxygen tension maps: application to glioblastoma and less aggressive
  gliomas. Sci Rep. 2017;7:10210. doi: \href{https://doi.org/10.1038/s41598-017-08646-y}{\nolinkurl{10.1038/s41598-017-08646-y}}.\par

\noindent\hangindent=1.5em\hangafter=1 \hypertarget{ref:17}{}Chakhoyan A, Yao J, Leu K, et al. Validation of vessel size imaging
  (VSI) in high-grade human gliomas using magnetic resonance imaging,
  image-guided biopsies, and quantitative immunohistochemistry. Sci Rep.
  2019;9(1):2846. doi: \href{https://doi.org/10.1038/s41598-018-37564-w}{\nolinkurl{10.1038/s41598-018-37564-w}}.\par

\noindent\hangindent=1.5em\hangafter=1 \hypertarget{ref:18}{}Chiarelli AM, Germuska M, Chandler H, et al. A flow-diffusion model of
  oxygen transport for quantitative mapping of cerebral metabolic rate
  of oxygen (CMRO2) with single gas calibrated fMRI. J Cereb Blood Flow
  Metab. 2022;42(7):1192--1209. doi: \href{https://doi.org/10.1177/0271678X221077332}{\nolinkurl{10.1177/0271678X221077332}}.\par

\noindent\hangindent=1.5em\hangafter=1 \hypertarget{ref:19}{}Cho J, Lee J, An H, Goyal MS, Su Y, Wang Y. Cerebral oxygen extraction
  fraction (OEF): comparison of challenge-free gradient echo QSM+qBOLD
  (QQ) with 15O PET in healthy adults. J Cereb Blood Flow Metab.
  2021;41(7):1658--1668. doi: \href{https://doi.org/10.1177/0271678X20973951}{\nolinkurl{10.1177/0271678X20973951}}.\par

\noindent\hangindent=1.5em\hangafter=1 \hypertarget{ref:20}{}Cribaro GP, Saavedra-López E, Romarate L, et al. Three-dimensional
  vascular microenvironment landscape in human glioblastoma. Acta
  Neuropathol Commun. 2021;9(1):24. doi: \href{https://doi.org/10.1186/s40478-020-01115-0}{\nolinkurl{10.1186/s40478-020-01115-0}}.\par

\noindent\hangindent=1.5em\hangafter=1 \hypertarget{ref:21}{}Dengler J, Frenzel C, Vajkoczy P, Wolf S, Horn P. Cerebral tissue
  oxygenation measured by two different probes: challenges and
  interpretation. Intensive Care Med. 2011;37(11):1809--1815.
  doi: \href{https://doi.org/10.1007/s00134-011-2316-z}{\nolinkurl{10.1007/s00134-011-2316-z}}.\par

\noindent\hangindent=1.5em\hangafter=1 \hypertarget{ref:22}{}Dings J, Meixensberger J, Jäger A, Roosen K. Clinical experience with
  118 brain tissue oxygen partial pressure catheter probes.
  Neurosurgery. 1998;43(5):1082--1095.
  doi: \href{https://doi.org/10.1097/00006123-199811000-00045}{\nolinkurl{10.1097/00006123-199811000-00045}}.\par

\noindent\hangindent=1.5em\hangafter=1 \hypertarget{ref:23}{}Eggleton CD, Vadapalli A, Roy TK, Popel AS. Calculations of
  intracapillary oxygen tension distributions in muscle. Math Biosci.
  2000;167(2):123--143. doi: \href{https://doi.org/10.1016/S0025-5564(00)00038-9}{\nolinkurl{10.1016/S0025-5564(00)00038-9}}.\par

\noindent\hangindent=1.5em\hangafter=1 \hypertarget{ref:24}{}Emblem KE, Farrar CT, Gerstner ER, et al. Vessel calibre---a potential
  MRI biomarker of tumour response in clinical trials. Nat Rev Clin
  Oncol. 2014;11(10):566--584. doi: \href{https://doi.org/10.1038/nrclinonc.2014.126}{\nolinkurl{10.1038/nrclinonc.2014.126}}.\par

\noindent\hangindent=1.5em\hangafter=1 \hypertarget{ref:25}{}Engle J, Saberi P, Bain P, Ikram A, Selim M, Soman S. Oxygen
  extraction fraction (OEF) values and applications in neurological
  diseases. Neurol Sci. 2024;45(7):3007--3020.
  doi: \href{https://doi.org/10.1007/s10072-024-07362-6}{\nolinkurl{10.1007/s10072-024-07362-6}}.\par

\noindent\hangindent=1.5em\hangafter=1 \hypertarget{ref:26}{}Fan AP, An H, Moradi F, et al. Quantification of brain oxygen
  extraction and metabolism with {[}15O{]}-gas PET: a technical review
  in the era of PET/MRI. NeuroImage. 2020;220:117136.
  doi: \href{https://doi.org/10.1016/j.neuroimage.2020.117136}{\nolinkurl{10.1016/j.neuroimage.2020.117136}}.\par

\noindent\hangindent=1.5em\hangafter=1 \hypertarget{ref:27}{}Fantini S, Sassaroli A, Tgavalekos KT, Kornbluth J. Cerebral blood
  flow and autoregulation: current measurement techniques and prospects
  for noninvasive optical methods. Neurophotonics. 2016;3(3):031411.
  doi: \href{https://doi.org/10.1117/1.NPh.3.3.031411}{\nolinkurl{10.1117/1.NPh.3.3.031411}}.\par

\noindent\hangindent=1.5em\hangafter=1 \hypertarget{ref:28}{}Feng ZC, Roberts EL Jr, Sick TJ, Rosenthal M. Depth profile of local
  oxygen tension and blood flow in rat cerebral cortex, white matter and
  hippocampus. Brain Res. 1988;445(2):280--288.
  doi: \href{https://doi.org/10.1016/0006-8993(88)91190-0}{\nolinkurl{10.1016/0006-8993(88)91190-0}}.\par

\noindent\hangindent=1.5em\hangafter=1 \hypertarget{ref:29}{}Gelman N, Gorell JM, Barker PB, et al. MR imaging of human brain at
  3.0 T: preliminary report on transverse relaxation rates and relation
  to estimated iron content. Radiology. 1999;210(3):759--767.
  doi: \href{https://doi.org/10.1148/radiology.210.3.r99fe41759}{\nolinkurl{10.1148/radiology.210.3.r99fe41759}}.\par

\noindent\hangindent=1.5em\hangafter=1 \hypertarget{ref:30}{}Germuska M, Chandler HL, Stickland RC, et al. Dual-calibrated fMRI
  measurement of absolute cerebral metabolic rate of oxygen consumption
  and effective oxygen diffusivity. NeuroImage. 2019;184:717--728.
  doi: \href{https://doi.org/10.1016/j.neuroimage.2018.09.035}{\nolinkurl{10.1016/j.neuroimage.2018.09.035}}.\par

\noindent\hangindent=1.5em\hangafter=1 \hypertarget{ref:31}{}Gerstner ER, Zhang Z, Fink JR, et al. ACRIN 6684: Assessment of tumor
  hypoxia in newly diagnosed glioblastoma using 18F-FMISO PET and MRI.
  Clin Cancer Res. 2016;22(20):5079--5086.
  doi: \href{https://doi.org/10.1158/1078-0432.CCR-15-2529}{\nolinkurl{10.1158/1078-0432.CCR-15-2529}}.\par

\noindent\hangindent=1.5em\hangafter=1 \hypertarget{ref:32}{}Grubb RL Jr, Derdeyn CP, Fritsch SM, et al. Importance of hemodynamic
  factors in the prognosis of symptomatic carotid occlusion. JAMA.
  1998;280(12):1055--1060. doi: \href{https://doi.org/10.1001/jama.280.12.1055}{\nolinkurl{10.1001/jama.280.12.1055}}.\par

\noindent\hangindent=1.5em\hangafter=1 \hypertarget{ref:33}{}He X, Yablonskiy DA. Quantitative BOLD: mapping of human cerebral
  deoxygenated blood volume and oxygen extraction fraction: default
  state. Magn Reson Med. 2007;57(1):115--126. doi: \href{https://doi.org/10.1002/mrm.21108}{\nolinkurl{10.1002/mrm.21108}}.\par

\noindent\hangindent=1.5em\hangafter=1 \hypertarget{ref:34}{}Herculano-Houzel S, Rothman DL. From a Demand-Based to a
  Supply-Limited Framework of Brain Metabolism. Front Integr Neurosci.
  2022;16:818685. doi: \href{https://doi.org/10.3389/fnint.2022.818685}{\nolinkurl{10.3389/fnint.2022.818685}}.\par

\noindent\hangindent=1.5em\hangafter=1 \hypertarget{ref:35}{}Hillestad T, Hompland T, Fjeldbo CS, et al. MRI distinguishes tumor
  hypoxia levels of different prognostic and biological significance in
  cervical cancer. Cancer Res. 2020;80(18):3993--4003.
  doi: \href{https://doi.org/10.1158/0008-5472.CAN-20-0950}{\nolinkurl{10.1158/0008-5472.CAN-20-0950}}.\par

\noindent\hangindent=1.5em\hangafter=1 \hypertarget{ref:36}{}Hoffmann M, Billot B, Greve DN, Iglesias JE, Fischl B, Dalca AV.
  SynthMorph: Learning Contrast-Invariant Registration Without Acquired
  Images. IEEE Trans Med Imaging. 2022 Mar;41(3):543-558. doi: \href{https://doi.org/10.1109/TMI.2021.3116879}{\nolinkurl{10.1109/TMI.2021.3116879}}. Epub 2022 Mar 2. PMID: \href{https://pubmed.ncbi.nlm.nih.gov/34587005/}{34587005}; PMCID:
  PMC8891043.\par

\noindent\hangindent=1.5em\hangafter=1 \hypertarget{ref:37}{}Hoffmann M, Hoopes A, Greve DN, Fischl B, Dalca AV. Anatomy-aware and
  acquisition-agnostic joint registration with SynthMorph. Imaging
  Neurosci (Camb). 2024;2:1--33. doi: \href{https://doi.org/10.1162/imag}{\nolinkurl{10.1162/imag}}\_a\_00197.\par

\noindent\hangindent=1.5em\hangafter=1 \hypertarget{ref:38}{}Hompland T, Hole KH, Ragnum HB, et al. Combined MR imaging of oxygen
  consumption and supply reveals tumor hypoxia and aggressiveness in
  prostate cancer patients. Cancer Res. 2018;78(16):4774--4785.
  doi: \href{https://doi.org/10.1158/0008-5472.CAN-17-3806}{\nolinkurl{10.1158/0008-5472.CAN-17-3806}}.\par

\noindent\hangindent=1.5em\hangafter=1 \hypertarget{ref:39}{}Hua J, Liu P, Kim T, Donahue M, Rane S, Chen JJ, Qin Q, Kim SG. MRI
  techniques to measure arterial and venous cerebral blood volume.
  Neuroimage. 2019 Feb 15;187:17-31. doi: \href{https://doi.org/10.1016/j.neuroimage.2018.02.027}{\nolinkurl{10.1016/j.neuroimage.2018.02.027}}. Epub 2018 Feb 16. PMID: \href{https://pubmed.ncbi.nlm.nih.gov/29458187/}{29458187};
  PMCID: PMC6095829.\par

\noindent\hangindent=1.5em\hangafter=1 \hypertarget{ref:40}{}Ibaraki M, Ito H, Shimosegawa E, et al. Cerebral vascular mean transit
  time in healthy humans: a comparative study with PET and dynamic
  susceptibility contrast-enhanced MRI. J Cereb Blood Flow Metab.
  2007;27(2):404--413. doi: \href{https://doi.org/10.1038/sj.jcbfm.9600337}{\nolinkurl{10.1038/sj.jcbfm.9600337}}.\par

\noindent\hangindent=1.5em\hangafter=1 \hypertarget{ref:41}{}Ibaraki M, Miura S, Shimosegawa E, et al. Quantification of cerebral
  blood flow and oxygen metabolism with 3-dimensional PET and 15O:
  validation by comparison with 2-dimensional PET. J Nucl Med.
  2008;49(1):50--59. doi: \href{https://doi.org/10.2967/jnumed.107.044008}{\nolinkurl{10.2967/jnumed.107.044008}}.\par

\noindent\hangindent=1.5em\hangafter=1 \hypertarget{ref:42}{}Ito H, Kanno I, Takahashi K, Ibaraki M, Miura S. Regional distribution
  of human cerebral vascular mean transit time measured by positron
  emission tomography. NeuroImage. 2003;19(3):1163--1169.
  doi: \href{https://doi.org/10.1016/S1053-8119(03)00156-3}{\nolinkurl{10.1016/S1053-8119(03)00156-3}}.\par

\noindent\hangindent=1.5em\hangafter=1 \hypertarget{ref:43}{}Jeffcote T, Lu KY, Lewis P, Gantner D, Battistuzzo CR, Udy AA. Brain
  tissue oxygen monitoring in moderate-to-severe traumatic brain injury:
  physiological determinants, clinical interventions and current
  randomised controlled trial evidence. Crit Care Resusc.
  2024;26(3):204--209. doi: \href{https://doi.org/10.1016/j.ccrj.2024.05.003}{\nolinkurl{10.1016/j.ccrj.2024.05.003}}.\par

\noindent\hangindent=1.5em\hangafter=1 \hypertarget{ref:44}{}Jensen M, Oski FA, Nathan DG, Bunn HF. Hemoglobin Syracuse
  (\ensuremath{\alpha_2\beta_2}-143(H21)His\ensuremath{\to}Pro), a new high-affinity variant detected by
  special electrophoretic methods: observations on the auto-oxidation of
  normal and variant hemoglobins. J Clin Invest. 1975;55(3):469--477.
  doi: \href{https://doi.org/10.1172/JCI107953}{\nolinkurl{10.1172/JCI107953}}.\par

\noindent\hangindent=1.5em\hangafter=1 \hypertarget{ref:45}{}Jespersen SN, Østergaard L. The roles of cerebral blood flow,
  capillary transit time heterogeneity, and oxygen tension in brain
  oxygenation and metabolism. J Cereb Blood Flow Metab.
  2012;32(2):264--277. doi: \href{https://doi.org/10.1038/jcbfm.2011.153}{\nolinkurl{10.1038/jcbfm.2011.153}}.\par

\noindent\hangindent=1.5em\hangafter=1 \hypertarget{ref:46}{}Ji X, Ferreira T, Friedman B, Liu R, Liechty H, Bas E, Chandrashekar
  J, Kleinfeld D. Brain microvasculature has a common topology with
  local differences in geometry that match metabolic load. Neuron.
  2021;109(7):1168--1187.e13. doi: \href{https://doi.org/10.1016/j.neuron.2021.02.006}{\nolinkurl{10.1016/j.neuron.2021.02.006}}.\par

\noindent\hangindent=1.5em\hangafter=1 \hypertarget{ref:48}{}Kassissia IG, Goresky CA, Rose CP, et al. Tracer oxygen distribution
  is barrier-limited in the cerebral microcirculation. Circ Res.
  1995;77(6):1201--1211. doi: \href{https://doi.org/10.1161/01.res.77.6.1201}{\nolinkurl{10.1161/01.res.77.6.1201}}.\par

\noindent\hangindent=1.5em\hangafter=1 \hypertarget{ref:49}{}Keeley TP, Mann GE. Defining physiological normoxia for improved
  translation of cell physiology to animal models and humans. Physiol
  Rev. 2019;99(1):161--234. doi: \href{https://doi.org/10.1152/physrev.00041.2017}{\nolinkurl{10.1152/physrev.00041.2017}}.\par

\noindent\hangindent=1.5em\hangafter=1 \hypertarget{ref:50}{}Kiselev VG, Strecker R, Ziyeh S, Speck O, Hennig J. Vessel size
  imaging in humans. Magn Reson Med. 2005;53(3):553--563.
  doi: \href{https://doi.org/10.1002/mrm.20383}{\nolinkurl{10.1002/mrm.20383}}.\par

\noindent\hangindent=1.5em\hangafter=1 \hypertarget{ref:51}{}Kobayashi K, Manabe O, Hirata K, et al. Influence of the scan time
  point when assessing hypoxia in 18F-fluoromisonidazole PET: 2 vs. 4 h.
  Eur J Nucl Med Mol Imaging. 2020;47(8):1833--1842.
  doi: \href{https://doi.org/10.1007/s00259-019-04626-8}{\nolinkurl{10.1007/s00259-019-04626-8}}.\par

\noindent\hangindent=1.5em\hangafter=1 \hypertarget{ref:52}{}Kufer J, Preibisch C, Epp S, et al. Imaging effective oxygen
  diffusivity in the human brain with multiparametric magnetic resonance
  imaging. J Cereb Blood Flow Metab. 2022;42(2):349--363.
  doi: \href{https://doi.org/10.1177/0271678X211048412}{\nolinkurl{10.1177/0271678X211048412}}.\par

\noindent\hangindent=1.5em\hangafter=1 \hypertarget{ref:53}{}Lee H, Englund EK, Wehrli FW. Interleaved quantitative BOLD: combining
  extravascular \ensuremath{R_2^\prime}- and intravascular \ensuremath{R_2}-measurements for estimation of
  deoxygenated blood volume and hemoglobin oxygen saturation.
  NeuroImage. 2018;174:420--431. doi: \href{https://doi.org/10.1016/j.neuroimage.2018.03.043}{\nolinkurl{10.1016/j.neuroimage.2018.03.043}}.\par

\noindent\hangindent=1.5em\hangafter=1 \hypertarget{ref:54}{}Lee H, Wehrli FW. Whole-brain 3D mapping of oxygen metabolism using
  constrained quantitative BOLD. NeuroImage. 2022;250:118952.
  doi: \href{https://doi.org/10.1016/j.neuroimage.2022.118952}{\nolinkurl{10.1016/j.neuroimage.2022.118952}}.\par

\noindent\hangindent=1.5em\hangafter=1 \hypertarget{ref:55}{}Liu CY, Eskin SG, Hellums JD. The oxygen permeability of cultured
  endothelial cell monolayers. Adv Exp Med Biol. 1994;345:723--730.
  doi: \href{https://doi.org/10.1007/978-1-4615-2468-7}{\nolinkurl{10.1007/978-1-4615-2468-7}}\_95.\par

\noindent\hangindent=1.5em\hangafter=1 \hypertarget{ref:56}{}Liu Z, Spincemaille P, Yao Y, Zhang Y, Wang Y. MEDI+0: morphology
  enabled dipole inversion with automatic uniform cerebrospinal fluid
  zero reference for quantitative susceptibility mapping. Magn Reson
  Med. 2018;79(5):2795--2803. doi: \href{https://doi.org/10.1002/mrm.26946}{\nolinkurl{10.1002/mrm.26946}}.\par

\noindent\hangindent=1.5em\hangafter=1 \hypertarget{ref:57}{}Liu X, Yin Y, Shan Y, et al. Oxygen extraction fraction mapping based
  combining quantitative susceptibility mapping and quantitative blood
  oxygenation level-dependent imaging model using multi-delay PCASL.
  Brain Res. 2025;1846:149259. doi: \href{https://doi.org/10.1016/j.brainres.2024.149259}{\nolinkurl{10.1016/j.brainres.2024.149259}}.\par

\noindent\hangindent=1.5em\hangafter=1 \hypertarget{ref:58}{}Lücker A, Secomb TW, Weber B, Jenny P. The relative influence of
  hematocrit and red blood cell velocity on oxygen transport from
  capillaries to tissue. Microcirculation. 2017;24(3):e12337.
  doi: \href{https://doi.org/10.1111/micc.12337}{\nolinkurl{10.1111/micc.12337}}.\par

\noindent\hangindent=1.5em\hangafter=1 \hypertarget{ref:59}{}Lücker A, Secomb TW, Barrett MJP, Weber B, Jenny P. The Relation
  Between Capillary Transit Times and Hemoglobin Saturation
  Heterogeneity. Part 2: Capillary Networks. Front Physiol. 2018;9:1296.
  doi: \href{https://doi.org/10.3389/fphys.2018.01296}{\nolinkurl{10.3389/fphys.2018.01296}}.\par

\noindent\hangindent=1.5em\hangafter=1 \hypertarget{ref:60}{}Lu H, Clingman C, Golay X, van Zijl PCM. Determining the longitudinal
  relaxation time (T1) of blood at 3.0 Tesla. Magn Reson Med.
  2004;52(3):679--682. doi: \href{https://doi.org/10.1002/mrm.20178}{\nolinkurl{10.1002/mrm.20178}}.\par

\noindent\hangindent=1.5em\hangafter=1 \hypertarget{ref:61}{}Mahler M, Louy C, Homsher E, Peskoff A. Reappraisal of diffusion,
  solubility, and consumption of oxygen in frog skeletal muscle, with
  applications to muscle energy balance. J Gen Physiol.
  1985;86(1):105--134. doi: \href{https://doi.org/10.1085/jgp.86.1.105}{\nolinkurl{10.1085/jgp.86.1.105}}.\par

\noindent\hangindent=1.5em\hangafter=1 \hypertarget{ref:62}{}Marengo-Rowe AJ. Structure-function relations of human hemoglobins.
  Proc (Bayl Univ Med Cent). 2006;19(3):239--245.
  doi: \href{https://doi.org/10.1080/08998280.2006.11928171}{\nolinkurl{10.1080/08998280.2006.11928171}}.\par

\noindent\hangindent=1.5em\hangafter=1 \hypertarget{ref:63}{}Markiewicz CJ, Gorgolewski KJ, Feingold F, et al. The OpenNeuro
  resource for sharing of neuroscience data. eLife. 2021;10:e71774.
  doi: \href{https://doi.org/10.7554/eLife.71774}{\nolinkurl{10.7554/eLife.71774}}.\par

\noindent\hangindent=1.5em\hangafter=1 \hypertarget{ref:64}{}Menon DK, Coles JP, Gupta AK, et al. Diffusion limited oxygen delivery
  following head injury. Crit Care Med. 2004;32(6):1384--1390.
  doi: \href{https://doi.org/10.1097/01.CCM.0000127777.16609.08}{\nolinkurl{10.1097/01.CCM.0000127777.16609.08}}.\par

\noindent\hangindent=1.5em\hangafter=1 \hypertarget{ref:65}{}Mollan TL, Abraham B, Strader MB, et al. Familial secondary
  erythrocytosis due to increased oxygen affinity is caused by
  destabilization of the T state of hemoglobin Brigham
  (\ensuremath{\alpha_2\beta_2}(Pro100Leu)). Protein Sci. 2012;21(10):1444--1455.
  doi: \href{https://doi.org/10.1002/pro.2130}{\nolinkurl{10.1002/pro.2130}}.\par

\noindent\hangindent=1.5em\hangafter=1 \hypertarget{ref:66}{}Mozumder M, Pozo JM, Coelho S, Costantini M, Simpson J, Highley JR,
  Ince PG, Frangi AF. Quantitative histomorphometry of capillary
  microstructure in deep white matter. Neuroimage Clin. 2019;23:101839.
  doi: \href{https://doi.org/10.1016/j.nicl.2019.101839}{\nolinkurl{10.1016/j.nicl.2019.101839}}.\par

\noindent\hangindent=1.5em\hangafter=1 \hypertarget{ref:67}{}Nielsen RB, Egefjord L, Angleys H, et al. Capillary dysfunction is
  associated with symptom severity and neurodegeneration in Alzheimer's
  disease. Alzheimers Dement. 2017;13(10):1143--1153.
  doi: \href{https://doi.org/10.1016/j.jalz.2017.02.007}{\nolinkurl{10.1016/j.jalz.2017.02.007}}.\par

\noindent\hangindent=1.5em\hangafter=1 \hypertarget{ref:68}{}Nortje J, Gupta AK. The role of tissue oxygen monitoring in patients
  with acute brain injury. Br J Anaesth. 2006;97(1):95--106.
  doi: \href{https://doi.org/10.1093/bja/ael137}{\nolinkurl{10.1093/bja/ael137}}.\par

\noindent\hangindent=1.5em\hangafter=1 \hypertarget{ref:69}{}O'Connor JPB, Boult JKR, Jamin Y, et al. Oxygen-enhanced MRI
  accurately identifies, quantifies, and maps tumor hypoxia in
  preclinical cancer models. Cancer Res. 2016;76(4):787--795.
  doi: \href{https://doi.org/10.1158/0008-5472.CAN-15-2062}{\nolinkurl{10.1158/0008-5472.CAN-15-2062}}.\par

\noindent\hangindent=1.5em\hangafter=1 \hypertarget{ref:70}{}O'Riordan JF, Goldstick TK, Ditzel J, Ernest JT. Characterization of
  oxygen-hemoglobin equilibrium curves using nonlinear regression of the
  Hill equation: parameter values for normal human adults. Adv Exp Med
  Biol. 1983;159:435--444. doi: \href{https://doi.org/10.1007/978-1-4684-7790-0}{\nolinkurl{10.1007/978-1-4684-7790-0}}\_37.\par

\noindent\hangindent=1.5em\hangafter=1 \hypertarget{ref:71}{}Oneglia C, Fabris C, Modica A, Rossi CM, Bigo P, Ricco G. The oxygen
  affinity of normal human whole blood measured by double tonometry. I.
  P50 and n factor. Boll Soc Ital Biol Sper. 1984;60(2):421--427.
  PMID: \href{https://pubmed.ncbi.nlm.nih.gov/6712804/}{6712804}.\par

\noindent\hangindent=1.5em\hangafter=1 \hypertarget{ref:72}{}Pennings FA, Schuurman PR, van den Munckhof P, Bouma GJ. Brain tissue
  oxygen pressure monitoring in awake patients during functional
  neurosurgery: the assessment of normal values. J Neurotrauma.
  2008;25(10):1173--1177. doi: \href{https://doi.org/10.1089/neu.2007.0402}{\nolinkurl{10.1089/neu.2007.0402}}.\par

\noindent\hangindent=1.5em\hangafter=1 \hypertarget{ref:73}{}Pries AR, Secomb TW, Gaehtgens P, Gross JF. Blood flow in
  microvascular networks. Experiments and simulation. Circ Res.
  1990;67(4):826--834. doi: \href{https://doi.org/10.1161/01.RES.67.4.826}{\nolinkurl{10.1161/01.RES.67.4.826}}.\par

\noindent\hangindent=1.5em\hangafter=1 \hypertarget{ref:74}{}Qiu Y, Tarbell JM. Numerical simulation of oxygen mass transfer in a
  compliant curved tube model of a coronary artery. Ann Biomed Eng.
  2000;28(1):26--38. doi: \href{https://doi.org/10.1114/1.251}{\nolinkurl{10.1114/1.251}}.\par

\noindent\hangindent=1.5em\hangafter=1 \hypertarget{ref:75}{}Qiu T, Ally A, Misra A, et al. A generalized approach to solving deep
  learning-based quantitative susceptibility mapping and quantitative
  blood oxygen level dependent magnitude (QSM + qBOLD or QQ) for oxygen
  extraction fraction (OEF) mapping across diverse acquisition schemes.
  \emph{Magn Reson Med.} 2026;96(6):2812--2821. doi:
  \href{https://doi.org/10.1002/mrm.70524?utm_source=chatgpt.com}{10.1002/mrm.70524}.\par

\noindent\hangindent=1.5em\hangafter=1 \hypertarget{ref:76}{}Read SJ, Hirano T, Abbott DF, et al. Identifying hypoxic tissue after
  acute ischemic stroke using PET and 18F-fluoromisonidazole. Neurology.
  1998;51(6):1617--1621. doi: \href{https://doi.org/10.1212/WNL.51.6.1617}{\nolinkurl{10.1212/WNL.51.6.1617}}.\par

\noindent\hangindent=1.5em\hangafter=1 \hypertarget{ref:77}{}Robba C, Battaglini D, Cinotti R, et al. Individualized thresholds of
  hypoxemia and hyperoxemia and their effect on outcome in acute brain
  injured patients: a secondary analysis of the ENIO study. Neurocrit
  Care. 2024;40(2):515--528. doi: \href{https://doi.org/10.1007/s12028-023-01761-x}{\nolinkurl{10.1007/s12028-023-01761-x}}.\par

\noindent\hangindent=1.5em\hangafter=1 \hypertarget{ref:78}{}Sakadžić S, Mandeville ET, Gagnon L, Musacchia JJ, Yaseen MA, Yucel
  MA, Lefebvre J, Lesage F, Dale AM, Eikermann-Haerter K, Ayata C,
  Srinivasan VJ, Lo EH, Devor A, Boas DA. Large arteriolar component of
  oxygen delivery implies a safe margin of oxygen supply to cerebral
  tissue. Nat Commun. 2014 Dec 8;5:5734. doi: \href{https://doi.org/10.1038/ncomms6734}{\nolinkurl{10.1038/ncomms6734}}. PMID: \href{https://pubmed.ncbi.nlm.nih.gov/25483924/}{25483924}; PMCID: PMC4260810.\par

\noindent\hangindent=1.5em\hangafter=1 \hypertarget{ref:79}{}Satterthwaite TD, Shinohara RT, Wolf DH, et al. Impact of puberty on
  the evolution of cerebral perfusion during adolescence. Proc Natl Acad
  Sci U S A. 2014;111(23):8643--8648. doi: \href{https://doi.org/10.1073/pnas.1400178111}{\nolinkurl{10.1073/pnas.1400178111}}.\par

\noindent\hangindent=1.5em\hangafter=1 \hypertarget{ref:80}{}Secomb TW, Bullock KV, Boas DA, Sakadžić S. The mass transfer
  coefficient for oxygen transport from blood to tissue in cerebral
  cortex. J Cereb Blood Flow Metab. 2020;40(8):1634--1646.
  doi: \href{https://doi.org/10.1177/0271678X19870068}{\nolinkurl{10.1177/0271678X19870068}}.\par

\noindent\hangindent=1.5em\hangafter=1 \hypertarget{ref:81}{}Sevchik BL, Shafiei G, Murtha K, et al. A longitudinal data resource
  to study brain development and transdiagnostic variation in executive
  function. Sci Data. Published online August 20, 2026.
  doi: \href{https://doi.org/10.1038/s41597-026-08095-1}{\nolinkurl{10.1038/s41597-026-08095-1}}.\par

\noindent\hangindent=1.5em\hangafter=1 \hypertarget{ref:82}{}Shao X, Jann K, Ma SJ, et al. Comparison between blood--brain barrier
  water exchange rate and permeability to gadolinium-based contrast
  agent in an elderly cohort. Front Neurosci. 2020;14:571480.
  doi: \href{https://doi.org/10.3389/fnins.2020.571480}{\nolinkurl{10.3389/fnins.2020.571480}}.\par

\noindent\hangindent=1.5em\hangafter=1 \hypertarget{ref:83}{}Shao X, Zhao C, Shou Q, St Lawrence KS, Wang DJJ. Quantification of
  blood--brain barrier water exchange and permeability with multidelay
  diffusion-weighted pseudo-continuous arterial spin labeling. Magn
  Reson Med. 2023;89(5):1990--2004. doi: \href{https://doi.org/10.1002/mrm.29581}{\nolinkurl{10.1002/mrm.29581}}.\par

\noindent\hangindent=1.5em\hangafter=1 \hypertarget{ref:84}{}Stadlbauer A, Mouridsen K, Doerfler A, et al. Recurrence of
  glioblastoma is associated with elevated microvascular transit time
  heterogeneity and increased hypoxia. J Cereb Blood Flow Metab.
  2018;38(3):422--432. doi: \href{https://doi.org/10.1177/0271678X17694905}{\nolinkurl{10.1177/0271678X17694905}}.\par

\noindent\hangindent=1.5em\hangafter=1 \hypertarget{ref:47}{}Stefanovic B, Hutchinson E, Yakovleva V, et al. Functional reactivity of cerebral capillaries. J Cereb Blood Flow Metab. 2008;28(5):961--972. doi: \href{https://doi.org/10.1038/sj.jcbfm.9600590}{\nolinkurl{10.1038/sj.jcbfm.9600590}}.\par

\noindent\hangindent=1.5em\hangafter=1 \hypertarget{ref:85}{}Sylvester KP, Clayton N, Cliff I, et al. ARTP statement on pulmonary
  function testing 2020. BMJ Open Respir Res. 2020;7(1):e000575.
  doi: \href{https://doi.org/10.1136/bmjresp-2020-000575}{\nolinkurl{10.1136/bmjresp-2020-000575}}.\par

\noindent\hangindent=1.5em\hangafter=1 \hypertarget{ref:86}{}Thompson JK, Peterson MR, Freeman RD. Single-neuron activity and
  tissue oxygenation in the cerebral cortex. Science.
  2003;299(5609):1070--1072. doi: \href{https://doi.org/10.1126/science.1079220}{\nolinkurl{10.1126/science.1079220}}.\par

\noindent\hangindent=1.5em\hangafter=1 \hypertarget{ref:87}{}Vafaee MS, Gjedde A. Model of blood--brain transfer of oxygen explains
  nonlinear flow-metabolism coupling during stimulation of visual
  cortex. J Cereb Blood Flow Metab. 2000;20(4):747--754.
  doi: \href{https://doi.org/10.1097/00004647-200004000-00012}{\nolinkurl{10.1097/00004647-200004000-00012}}.\par

\noindent\hangindent=1.5em\hangafter=1 \hypertarget{ref:88}{}Valabrègue R, Aubert A, Burger J, Bittoun J, Costalat R. Relation
  between cerebral blood flow and metabolism explained by a model of
  oxygen exchange. J Cereb Blood Flow Metab. 2003;23(5):536--545.
  doi: \href{https://doi.org/10.1097/01.WCB.0000055178.31872.38}{\nolinkurl{10.1097/01.WCB.0000055178.31872.38}}.\par

\noindent\hangindent=1.5em\hangafter=1 \hypertarget{ref:89}{}Veenith TV, Carter EL, Geeraerts T, et al. Pathophysiologic mechanisms
  of cerebral ischemia and diffusion hypoxia in traumatic brain injury.
  JAMA Neurol. 2016;73(5):542--550. doi: \href{https://doi.org/10.1001/jamaneurol.2016.0091}{\nolinkurl{10.1001/jamaneurol.2016.0091}}.\par

\noindent\hangindent=1.5em\hangafter=1 \hypertarget{ref:90}{}Winkler F, Kozin SV, Tong RT, et al. Kinetics of vascular
  normalization by VEGFR2 blockade governs brain tumor response to
  radiation: role of oxygenation, angiopoietin-1, and matrix
  metalloproteinases. Cancer Cell. 2004;6(6):553--563.
  doi: \href{https://doi.org/10.1016/j.ccr.2004.10.011}{\nolinkurl{10.1016/j.ccr.2004.10.011}}.\par

\noindent\hangindent=1.5em\hangafter=1 \hypertarget{ref:91}{}Winslow RM, Morrissey JM, Berger RL, Smith PD, Gibson CC. Variability
  of oxygen affinity of normal blood: an automated method of
  measurement. J Appl Physiol Respir Environ Exerc Physiol.
  1978;45(2):289--297. doi: \href{https://doi.org/10.1152/jappl.1978.45.2.289}{\nolinkurl{10.1152/jappl.1978.45.2.289}}.\par

\noindent\hangindent=1.5em\hangafter=1 \hypertarget{ref:92}{}Woods JG, Achten E, Asllani I, et al. Recommendations for quantitative
  cerebral perfusion MRI using multi-timepoint arterial spin labeling:
  Acquisition, quantification, and clinical applications. \emph{Magn
  Reson Med.} 2024;92(2):469--495. doi:
  \href{https://doi.org/10.1002/mrm.30091?utm_source=chatgpt.com}{10.1002/mrm.30091}.\par

\noindent\hangindent=1.5em\hangafter=1 \hypertarget{ref:93}{}Xi G. {[}Successive detection of cortex oxygen partial pressure with
  oxygen microelectrodes in cats{]}. Zhonghua Yi Xue Za Zhi.
  1991;71(9):508--510, 36. Chinese. PMID: \href{https://pubmed.ncbi.nlm.nih.gov/1660778/}{1660778}.\par

\noindent\hangindent=1.5em\hangafter=1 \hypertarget{ref:94}{}Zhao MY, Tong E, Duarte Armindo R, Woodward A, Yeom KW, Moseley ME,
  Zaharchuk G. Measuring Quantitative Cerebral Blood Flow in Healthy
  Children: A Systematic Review of Neuroimaging Techniques. J Magn Reson
  Imaging. 2024 Jan;59(1):70-81. doi: \href{https://doi.org/10.1002/jmri.28758}{\nolinkurl{10.1002/jmri.28758}}. Epub 2023 May
  11. PMID: \href{https://pubmed.ncbi.nlm.nih.gov/37170640/}{37170640}; PMCID: PMC10638464.\par

\noindent\hangindent=1.5em\hangafter=1 \hypertarget{ref:95}{}Zhuang H, Deh K, Dimov A, Spincemaille P, Nyugen TD, Wang Y.
  Reproducibility of QQ (QSM\,+\,qBOLD) Oxygen Extraction Fraction (OEF)
  Mapping in the Brain at 3 and 1.5\,T. Magn Reson Med. 2026
  May;95(5):2746-2754. doi: \href{https://doi.org/10.1002/mrm.70242}{\nolinkurl{10.1002/mrm.70242}}. Epub 2026 Jan 23. PMID: \href{https://pubmed.ncbi.nlm.nih.gov/41578435/}{41578435}; PMCID: PMC13349079.\par
\normalsize

%% file: figures.tex
\clearpage\begin{figure}[p]\centering
\includegraphics[width=150mm,height=.71\textheight,keepaspectratio]{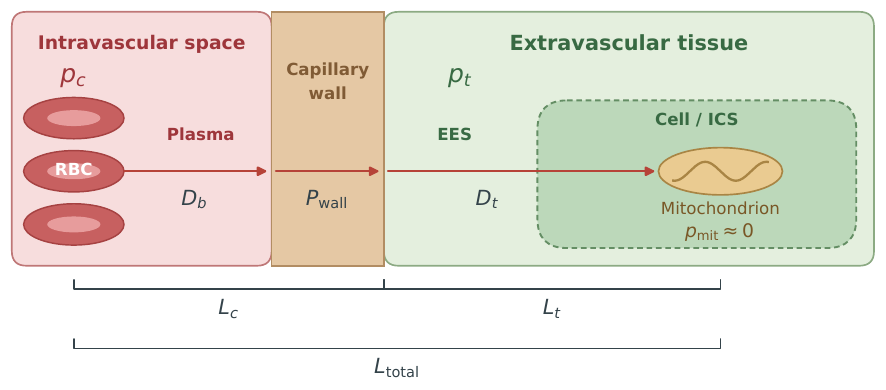}
\caption{\textbf{Conceptual representation of the proposed oxygen transport model.} Red arrows trace oxygen transport from red blood cells through the plasma (pink background), capillary wall (tan), extravascular extracellular space (EES, light green), and intracellular space (ICS, darker green) to the mitochondria (gold). Oxygen-transfer conductances \(L_c\) and \(L_t\) describe oxygen transport from the intravascular space to the perivascular tissue and from the tissue to the mitochondria, respectively, while \(L_{\mathrm{total}}\) represents the overall oxygen-transfer conductance. The three arrows denote intravascular diffusion (\(D_b\)), wall permeation (\(P_{\mathrm{wall}}\)), and tissue diffusion (\(D_t\)). The dashed outline marks the cell membrane. \(D_t\) denotes the effective oxygen diffusivity in tissue. Mitochondrial oxygen tension (\(p_{\mathrm{mit}}\)) is assumed to be approximately zero.}\label{fig:1}
\end{figure}
\clearpage\begin{figure}[p]\centering
\includegraphics[width=150mm,height=.71\textheight,keepaspectratio]{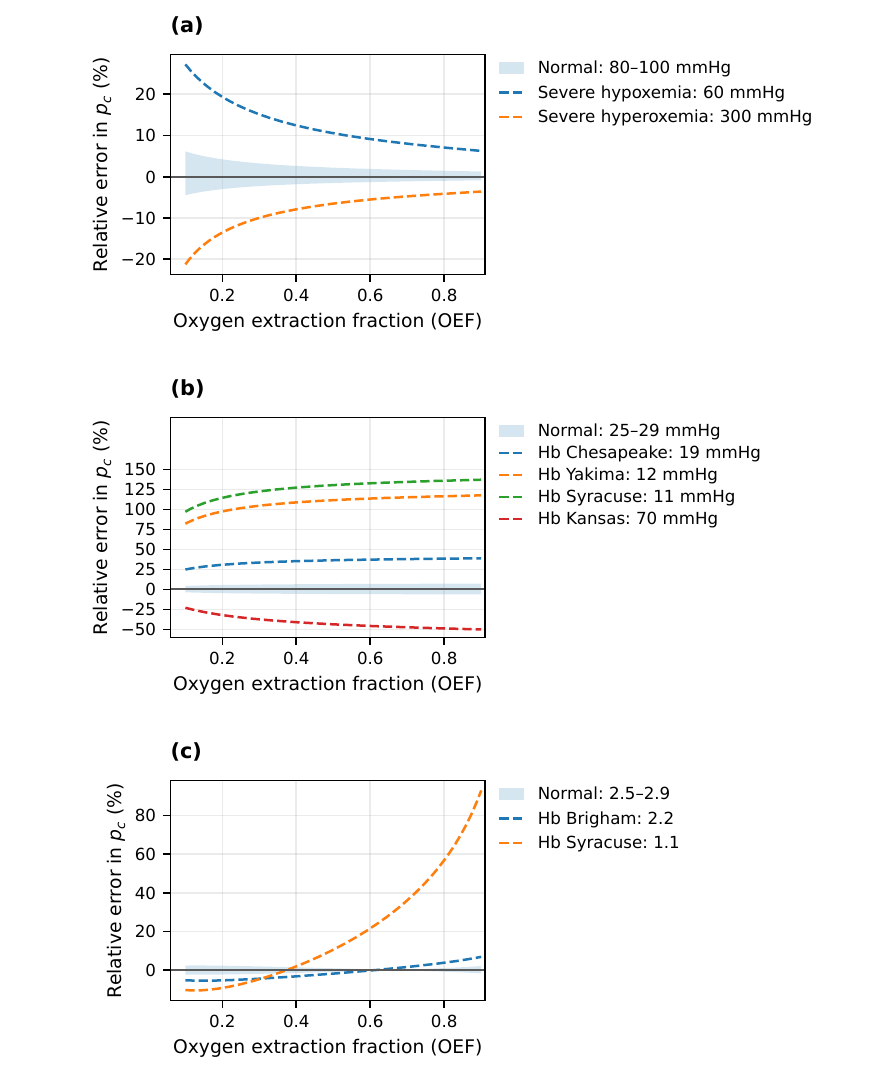}
\caption{\textbf{Effects of blood-side parameters on effective capillary oxygen tension.} Relative errors in \(p_c\) were calculated with respect to the reference physiological parameters (\(p_a\) = 90 mmHg, \(p_{50}\) = 27 mmHg, and \(h\) = 2.7) while independently varying (a) arterial oxygen tension, (b) hemoglobin half-saturation oxygen tension, and (c) Hill coefficient. Light blue shading shows normal physiological ranges. Dashed curves show (a) severe hypoxemia (blue) and hyperoxemia (orange), (b) Hb Chesapeake (blue), Hb Yakima (orange), Hb Syracuse (green), and Hb Kansas (red), and (c) Hb Brigham (blue) and Hb Syracuse (orange). Positive values indicate overestimation of \(p_c\). The effects of blood-side parameter variations were relatively small within normal physiological ranges, whereas substantially larger errors were observed under abnormal physiological conditions.}\label{fig:2}
\end{figure}
\clearpage\begin{figure}[p]\centering
\includegraphics[width=150mm,height=.71\textheight,keepaspectratio]{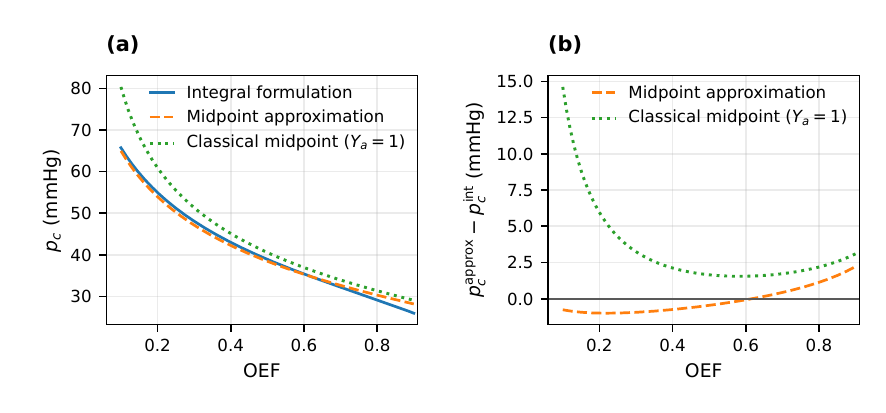}
\caption{\textbf{Comparison of methods for estimating effective capillary oxygen tension.} (a) Effective capillary oxygen tension as a function of OEF using the integral formulation (solid blue), midpoint approximation (dashed orange), and classical midpoint approximation (dotted green) assuming \(Y_a\) = 1. (b) Differences in \(p_c\) between the two midpoint approximations and the integral formulation. Colors and line styles are consistent across panels. The midpoint approximation closely agreed with the integral formulation, while the classical midpoint approximation consistently overestimated \(p_c\), particularly at low OEF values.}\label{fig:3}
\end{figure}
\clearpage\begin{figure}[p]\centering
\includegraphics[width=150mm,height=.71\textheight,keepaspectratio]{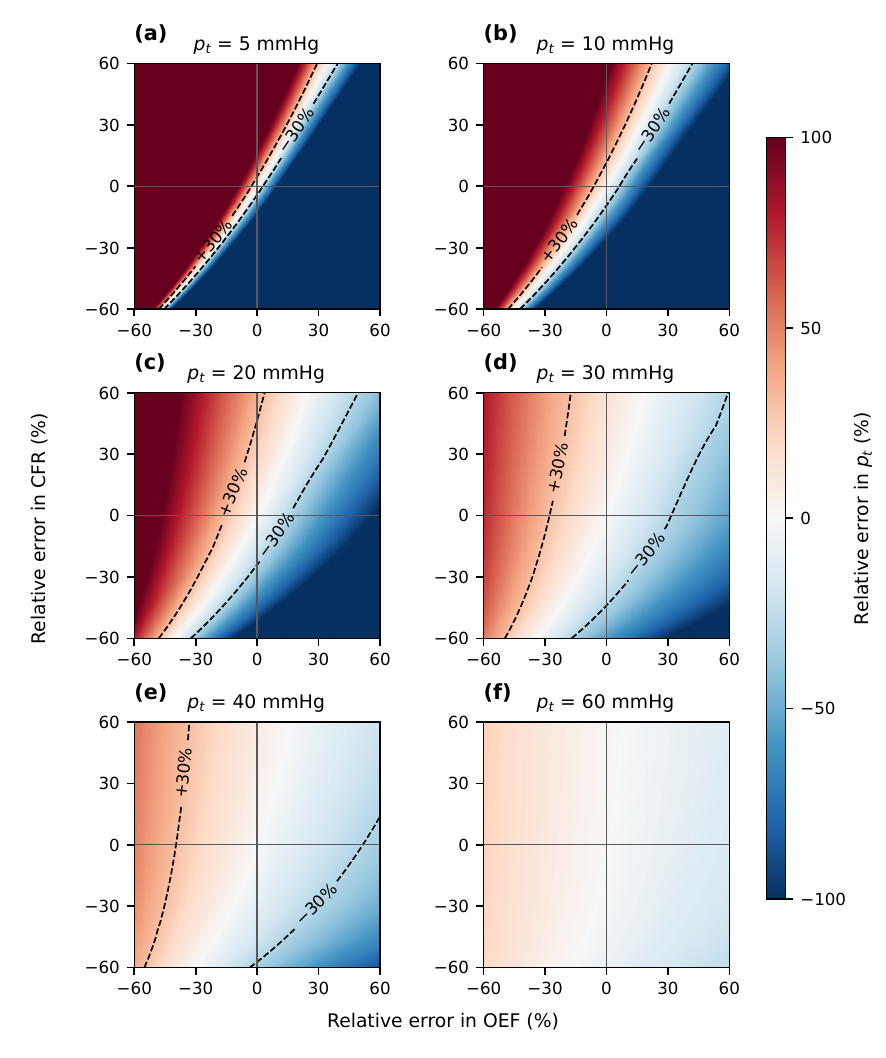}
\caption{\textbf{Effects of uncertainties in OEF and CFR on tissue oxygen tension estimation.} Median signed relative errors in \(p_t\) are shown for reference tissue oxygen tensions of (a) 5, (b) 10, (c) 20, (d) 30, (e) 40, and (f) 60 mmHg. Relative errors in OEF and CFR (\(L_c/F\)) were independently varied from -60\% to +60\%. Red indicates overestimation, blue indicates underestimation, and white indicates zero bias. Black dashed contours indicate relative errors of \(\pm\)30\% in \(p_t\). The range of acceptable parameter errors decreased substantially with decreasing tissue oxygen tension, with a narrower error tolerance for OEF than for CFR under hypoxic conditions. Errors in OEF and CFR in the same direction partially compensated for each other.}\label{fig:4}
\end{figure}
\clearpage\begin{figure}[p]\centering
\includegraphics[width=150mm,height=.71\textheight,keepaspectratio]{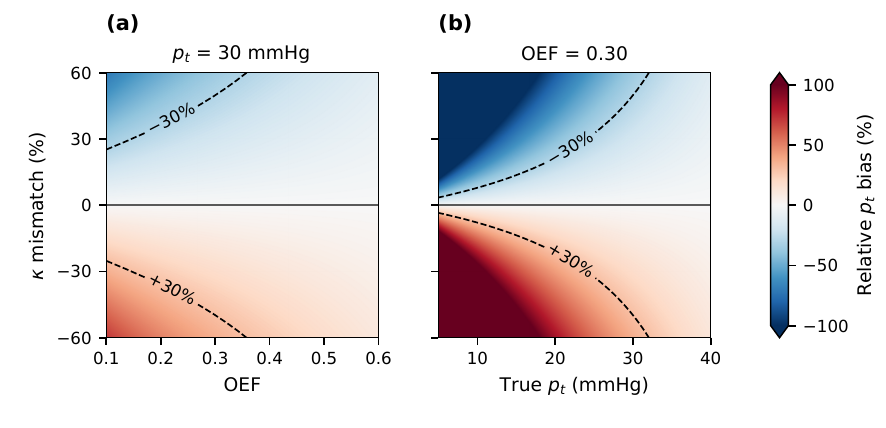}
\caption{\textbf{Effects of \(\kappa\) mismatch on tissue oxygen tension estimation.} Relative biases in \(p_t\) are shown as functions of \(\kappa\) mismatch and (a) OEF at a fixed tissue oxygen tension of 30 mmHg and (b) true tissue oxygen tension at a fixed OEF of 0.30. \(\kappa\) mismatch was varied from -60\% to +60\%. Red indicates overestimation, blue indicates underestimation, and white indicates zero bias. Black dashed contours indicate relative \(p_t\) biases of \(\pm\)30\%. The magnitude of \(p_t\) bias increased with decreasing OEF and decreasing tissue oxygen tension, indicating greater sensitivity to \(\kappa\) mismatch under hypoxic conditions.}\label{fig:5}
\end{figure}
\clearpage\begin{figure}[p]\centering
\includegraphics[width=150mm,height=.71\textheight,keepaspectratio]{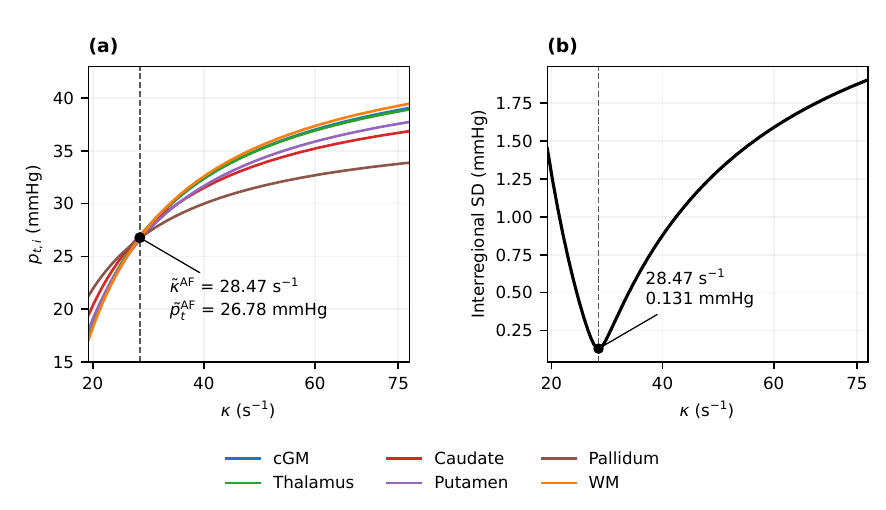}
\caption{\textbf{Autofocusing of regional tissue oxygen tensions.} (a) Regional \(p_{t,i}\) as a function of the candidate \(\kappa\) in six brain regions, calculated from tissue-fraction-weighted group-averaged MRI parameters (N = 41). Curves show cGM (blue), thalamus (green), caudate (red), putamen (purple), pallidum (brown), and WM (orange). (b) Interregional SD of the six regional mean \(p_t\) values as a function of \(\kappa\) (black curve). The minimum interregional SD of 0.131 mmHg was obtained at \(\tilde{\kappa}^{\mathrm{AF}}\) = 28.47 s\(^{-1}\), yielding an estimated homeostatic tissue oxygen tension (\(\tilde{p}_t^{\mathrm{AF}}\)) of 26.78 mmHg. The equal-region mean of the reconstructed \(p_t\) was also 26.78 mmHg. Black dots and gray dashed vertical lines mark the solution at \(\tilde{\kappa}^{\mathrm{AF}}\).}\label{fig:6}
\end{figure}
\clearpage\begin{figure}[p]\centering
\includegraphics[width=150mm,height=.71\textheight,keepaspectratio]{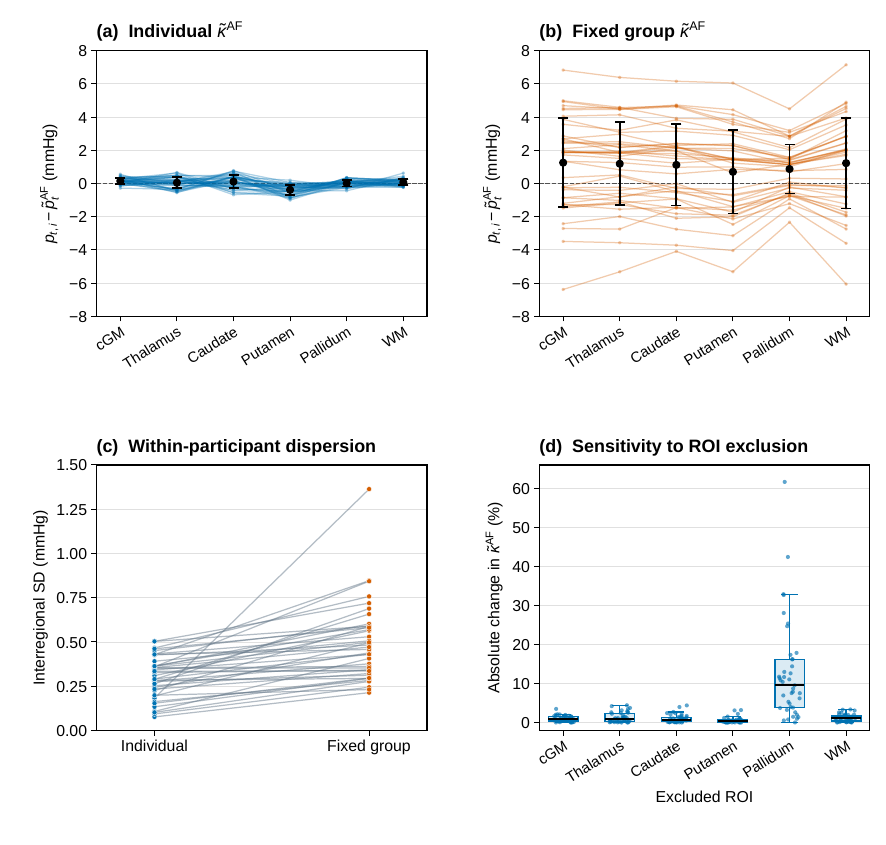}
\caption{\textbf{Regional tissue oxygen tension and sensitivity to reference region selection in 41 participants.} (a,b) Regional deviations from each participant’s \(\tilde{p}_t^{\mathrm{AF}}\) under individual AF (blue) and fixed group calibration (orange, \(\tilde{\kappa}^{\mathrm{AF}}=28.47\) s\(^{-1}\)), respectively. Each thin line connects one participant’s six regions. Black points and error bars show the mean and SD across participants. (c) Gray lines connect each participant’s interregional SDs (denominator six) for individual AF (blue) and fixed group calibration (orange). Individual AF minimizes this SD by design and yielded a lower value in all 41 participants. (d) Blue points show individual absolute percentage changes in \(\tilde{\kappa}^{\mathrm{AF}}\) after each region was omitted, relative to the six-region estimate. Light blue boxes span the interquartile range, with black lines marking the medians. Whiskers extend to the most extreme values within 1.5 interquartile ranges of the box. Omitting the pallidum produced the largest absolute change in 38 of 41 participants.}\label{fig:7}
\end{figure}
\clearpage\begin{figure}[p]\centering
\includegraphics[width=150mm,height=.71\textheight,keepaspectratio]{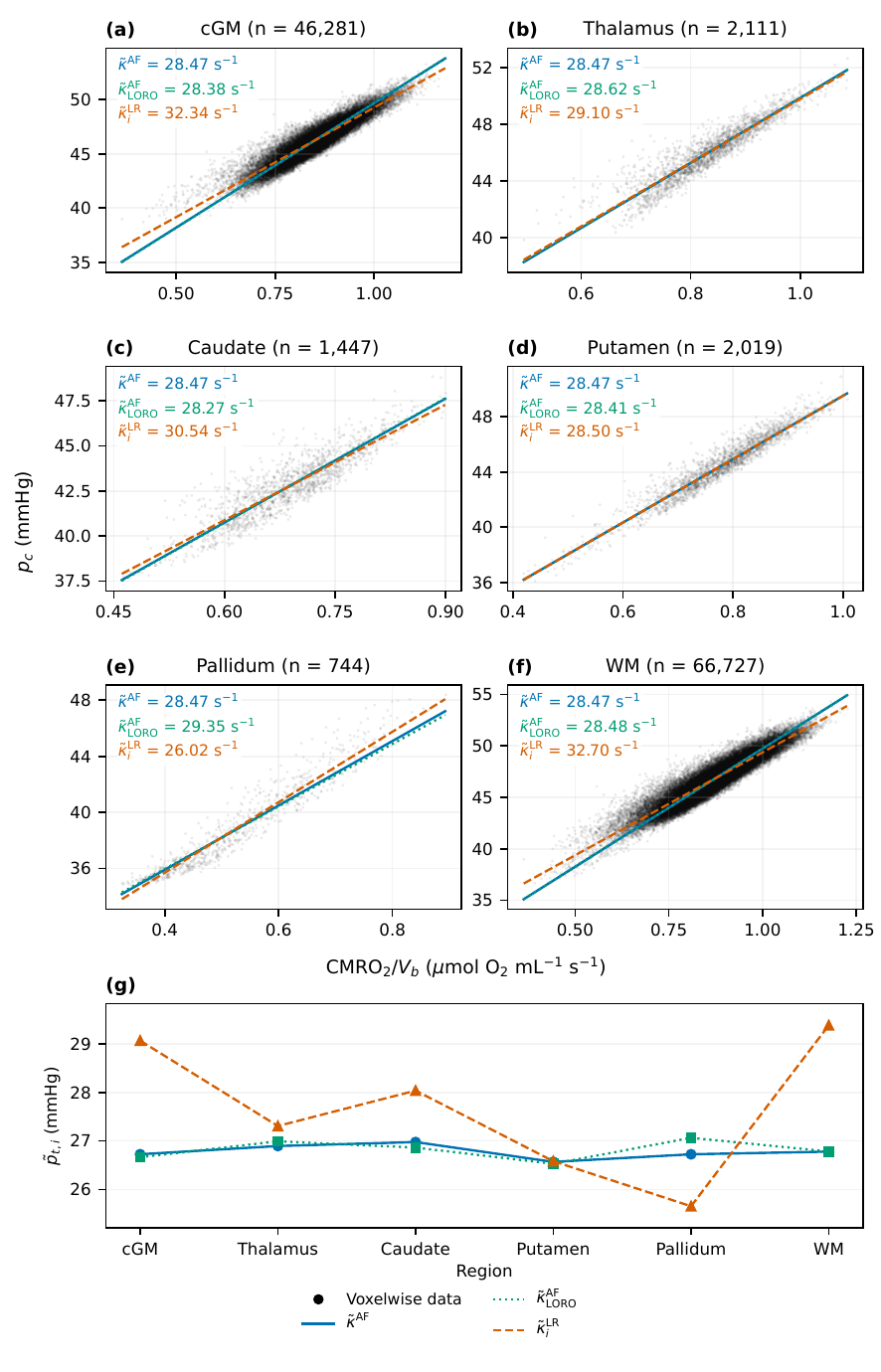}
\caption{\textbf{Regional linear relationships and AF with LORO.} Black points show voxelwise \(p_c\) versus \(\mathrm{CMRO}_2/V_b\) in (a) cGM, (b) thalamus, (c) caudate, (d) putamen, (e) pallidum, and (f) WM. The blue solid, green dotted, and orange dashed lines represent the relationships obtained using \(\tilde{\kappa}^{\mathrm{AF}}\), \(\tilde{\kappa}_{\mathrm{LORO}}^{\mathrm{AF}}\), and \(\tilde{\kappa}_i^{\mathrm{LR}}\), respectively. For AF with LORO, \(\tilde{\kappa}_{\mathrm{LORO}}^{\mathrm{AF}}\) was determined using the remaining five regions. (g) Blue circles, green squares, and orange triangles show regional estimates for AF, AF with LORO, and LR, respectively. The three sets of regional intercepts estimate \(\tilde{p}_{t,i}^{\mathrm{AF}}\), \(\tilde{p}_{t,i,\mathrm{LORO}}^{\mathrm{AF}}\), and \(\tilde{p}_{t,i}^{\mathrm{LR}}\), respectively. For AF and AF with LORO these intercepts equal the reconstructed regional means. The regional mean \(p_t\) values obtained with LORO were close to those obtained without LORO in all six regions.}\label{fig:8}
\end{figure}
\clearpage\begin{figure}[p]\centering
\includegraphics[width=150mm,height=.71\textheight,keepaspectratio]{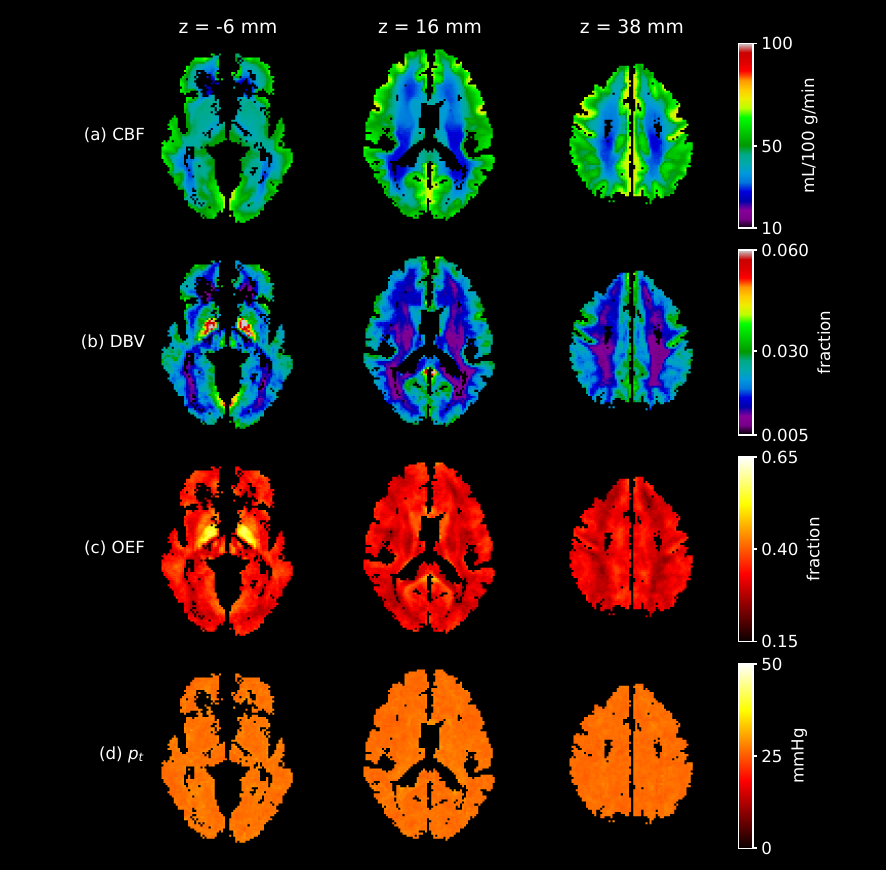}
\caption{\textbf{Group-averaged MRI-derived parameter maps and reconstructed tissue oxygen tension maps.} Maps of (a) CBF, (b) DBV, (c) OEF, and (d) \(p_t\) are shown at three axial levels in MNI152 space. Values increase from violet through blue, green, and yellow to red in (a,b) and from black through red and yellow to white in (c,d). Each row has its own color scale. CBF, DBV, and OEF maps were averaged across 41 participants. Tissue oxygen tension was subsequently calculated voxelwise from these group-averaged parameters using \(\tilde{\kappa}^{\mathrm{AF}}\) = 28.47 s\(^{-1}\). Despite substantial spatial variations in CBF, DBV, and OEF, the reconstructed \(p_t\) exhibited relatively uniform distributions across brain regions.}\label{fig:9}
\end{figure}
\clearpage\begin{figure}[p]\centering
\includegraphics[width=150mm,height=.71\textheight,keepaspectratio]{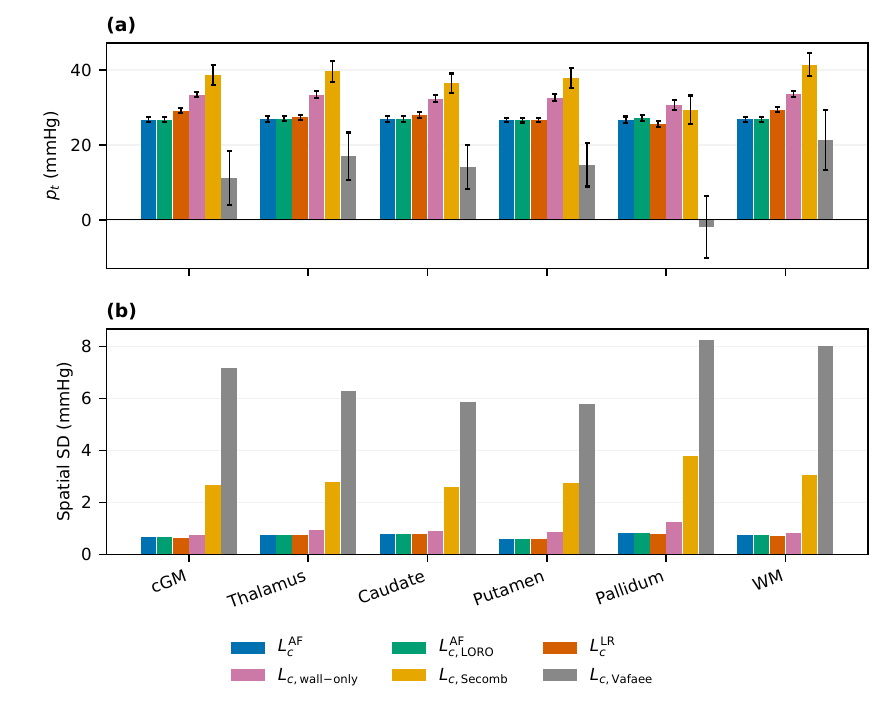}
\caption[Effects of different oxygen-transfer conductance models]{\textbf{Effects of different oxygen-transfer conductance models on tissue oxygen tension estimation.} Tissue oxygen tension was calculated using \(L_c\) derived from AF (\(L_c^{\mathrm{AF}}\), blue), AF with LORO (\(L_{c,\mathrm{LORO}}^{\mathrm{AF}}\), green), independent LR (\(L_c^{\mathrm{LR}}\), orange), capillary wall permeability alone (\(L_{c,\mathrm{wall\text{-}only}}\), pink), \hyperlink{ref:80}{Secomb et al.}~(2020) (\(L_{c,\mathrm{Secomb}}\), yellow), and \hyperlink{ref:87}{Vafaee and Gjedde (2000)} (\(L_{c,\mathrm{Vafaee}}\), gray). (a) Regional mean \(p_t\) with black error bars representing within-region spatial SDs. The equal-region mean \(p_t\) values across the six ROIs were 26.78, 26.82, 27.67, 32.64, 37.20, and 12.70 mmHg, respectively. (b) Within-region spatial SDs of \(p_t\). \(L_c^{\mathrm{AF}}\) and \(L_{c,\mathrm{LORO}}^{\mathrm{AF}}\) yielded similar regional mean \(p_t\) values and spatial SDs across all six brain regions.}\label{fig:10}
\end{figure}

%% file: tables.tex
\clearpage
{\small\setlength{\tabcolsep}{3pt}\renewcommand{\arraystretch}{1.2}
\begin{longtable}{@{}>{\raggedright\arraybackslash}p{.12\linewidth}>{\centering\arraybackslash}p{.12\linewidth}>{\raggedright\arraybackslash}p{.21\linewidth}>{\raggedright\arraybackslash}p{.47\linewidth}@{}}
\caption{\textbf{Reference physiological parameters.}}\label{tab:1}\\
\toprule
\textbf{Parameter} & \textbf{Value} & \textbf{Unit} & \textbf{Definition and source} \\
\midrule\endhead\bottomrule\endlastfoot
$\mathcal{B}_{\mathrm{O}_2}$ & 1.39 & mL \(\mathrm{O}_2\)/g Hb & Hüfner constant (\hyperlink{ref:10}{Bing et al., 2024}). \\
$C_a$ & 7.9969 & \(\mu\)mol \(\mathrm{O}_2\)/mL blood & Arterial oxygen content (Eq. \eqref{eq:8}). \\
$C_{\mathrm{Hb}}$ & 0.15 & g/mL & Hemoglobin concentration (\hyperlink{ref:10}{Bing et al., 2024}). \\
$D_b$ & 1341.10 & \(\mu\)m\(^2\)/s & Effective intravascular diffusivity (Eq. \eqref{eq:37}). \\
$D_{\mathrm{plasma}}$ & 2180 & \(\mu\)m\(^2\)/s & Oxygen diffusivity in plasma (\hyperlink{ref:58}{Lücker et al., 2017}). \\
$D_{\mathrm{RBC}}$ & 950 & \(\mu\)m\(^2\)/s & Oxygen diffusivity in red blood cells (\hyperlink{ref:58}{Lücker et al., 2017}). \\
$f_c$ & 0.33 & --- & Capillary fraction of cerebral blood volume for \(L_{c,\mathrm{wall\text{-}only}}\) (\hyperlink{ref:47}{Stefanovic et al., 2008}). \\
$f_v$ & 0.77 & --- & Deoxygenated blood volume fraction of cerebral blood volume (\hyperlink{ref:2}{An and Lin, 2002}; \hyperlink{ref:39}{Hua et al., 2019}). \\
$g_b$ & 0.3473 & \(\mu\mathrm{m}^{-1}\) & Effective geometric factor (Section~\ref{reference-physiological-parameters}). \\
$h$ & 2.7 & --- & Hill coefficient (\hyperlink{ref:91}{Winslow et al., 1978}; \hyperlink{ref:13}{Braumann et al., 1979}; \hyperlink{ref:70}{O'Riordan et al., 1983}; \hyperlink{ref:71}{Oneglia et al., 1984}). \\
$\mathrm{Hct}_D$ & 0.42 & --- & Discharge hematocrit (\hyperlink{ref:60}{Lu et al., 2004}). \\
$p_{50}$ & 27 & mmHg & Hemoglobin half-saturation oxygen tension (\hyperlink{ref:91}{Winslow et al., 1978}; \hyperlink{ref:13}{Braumann et al., 1979}; \hyperlink{ref:70}{O'Riordan et al., 1983}; \hyperlink{ref:71}{Oneglia et al., 1984}). \\
$p_a$ & 90 & mmHg & Arterial oxygen tension (\hyperlink{ref:85}{Sylvester et al., 2020}). \\
$P_{\mathrm{wall}}$ & 1.96 \(\times\) \(10^{-2}\) & cm/s & Capillary wall oxygen permeability (\hyperlink{ref:55}{Liu et al., 1994}; \hyperlink{ref:74}{Qiu and Tarbell, 2000}). \\
$\bar r$ & 3.0 & \(\mu\)m & Effective mean capillary radius (\hyperlink{ref:15}{Cassot et al., 2006}). \\
$r_{\mathrm{RBC}}/\bar r$ & 0.8 & --- & Effective red blood cell radius relative to capillary radius (\hyperlink{ref:59}{Lücker et al., 2018}). \\
$V_m$ & 25.45 & L/mol & Molar gas volume at 37 °C and 1 atm (calculated using the ideal gas law). \\
$Y_a$ & 0.9627 & --- & Arterial oxygen saturation (Eq. \eqref{eq:7}). \\
$\alpha_b$ & 3.11 \(\times\) \(10^{-5}\) & mL \(\mathrm{O}_2\)/(mL blood\(\cdot\)mmHg) & Blood oxygen solubility (\hyperlink{ref:10}{Bing et al., 2024}). \\
$\alpha_{\mathrm{plasma}}$ & 1.108 \(\times\) \(10^{-3}\) & \(\mu\)mol \(\mathrm{O}_2\)/(mL\(\cdot\)mmHg) & Plasma oxygen solubility (\hyperlink{ref:58}{Lücker et al., 2017}). \\
$\alpha_{\mathrm{RBC}}$ & 1.328 \(\times\) \(10^{-3}\) & \(\mu\)mol \(\mathrm{O}_2\)/(mL\(\cdot\)mmHg) & Red blood cell oxygen solubility (\hyperlink{ref:58}{Lücker et al., 2017}). \\
$\alpha_t$ & 1.53 \(\times\) \(10^{-3}\) & \(\mu\)mol \(\mathrm{O}_2\)/(mL tissue\(\cdot\)mmHg) & Tissue oxygen solubility (\hyperlink{ref:61}{Mahler et al., 1985}; \hyperlink{ref:23}{Eggleton et al., 2000}; \hyperlink{ref:80}{Secomb et al., 2020}). \\
$\rho$ & 1.05 & g/mL & Brain tissue density (\hyperlink{ref:6}{Barber et al., 1970}). \\
\end{longtable}
Reference and derived parameters used in the oxygen transport model and vascular volume conversion. The reference effective vessel radius is represented by the capillary radius (3.0 \(\mu\)m). \(f_c\) = 0.33 is assumed for the wall-only comparison; \(f_v\) = 0.77 is retained for DBV-to-CBV conversion.
}

\clearpage
{\small\setlength{\tabcolsep}{3pt}\renewcommand{\arraystretch}{1.2}
\begin{longtable}{@{}>{\raggedright\arraybackslash}m{.19\linewidth}*{6}{>{\centering\arraybackslash}m{.118\linewidth}}@{}}
\caption{\textbf{Regional MRI-derived parameters.}}\label{tab:2}\\
\toprule
\textbf{Parameter (unit)} & \textbf{Cortical GM} & \textbf{Thalamus} & \textbf{Caudate} & \textbf{Putamen} & \textbf{Pallidum} & \textbf{Cerebral WM} \\
\midrule\endhead\bottomrule\endlastfoot
CBF\newline\mbox{(mL/100 g/min)} & \begin{tabular}[c]{@{}c@{}}63.2\\{\fontsize{9}{10.4}\selectfont $\pm$ 12.0}\end{tabular} & \begin{tabular}[c]{@{}c@{}}46.9\\{\fontsize{9}{10.4}\selectfont $\pm$ 9.2}\end{tabular} & \begin{tabular}[c]{@{}c@{}}38.4\\{\fontsize{9}{10.4}\selectfont $\pm$ 7.8}\end{tabular} & \begin{tabular}[c]{@{}c@{}}43.5\\{\fontsize{9}{10.4}\selectfont $\pm$ 7.9}\end{tabular} & \begin{tabular}[c]{@{}c@{}}41.9\\{\fontsize{9}{10.4}\selectfont $\pm$ 7.5}\end{tabular} & \begin{tabular}[c]{@{}c@{}}42.0\\{\fontsize{9}{10.4}\selectfont $\pm$ 8.4}\end{tabular} \\
\(R_2\) (s\(^{-1}\)) & \begin{tabular}[c]{@{}c@{}}14.96\\{\fontsize{9}{10.4}\selectfont $\pm$ 0.62}\end{tabular} & \begin{tabular}[c]{@{}c@{}}18.84\\{\fontsize{9}{10.4}\selectfont $\pm$ 0.97}\end{tabular} & \begin{tabular}[c]{@{}c@{}}17.16\\{\fontsize{9}{10.4}\selectfont $\pm$ 1.24}\end{tabular} & \begin{tabular}[c]{@{}c@{}}18.26\\{\fontsize{9}{10.4}\selectfont $\pm$ 0.86}\end{tabular} & \begin{tabular}[c]{@{}c@{}}24.20\\{\fontsize{9}{10.4}\selectfont $\pm$ 1.22}\end{tabular} & \begin{tabular}[c]{@{}c@{}}18.45\\{\fontsize{9}{10.4}\selectfont $\pm$ 0.58}\end{tabular} \\
DBV (fraction) & \begin{tabular}[c]{@{}c@{}}0.0281\\{\fontsize{9}{10.4}\selectfont $\pm$ 0.0055}\end{tabular} & \begin{tabular}[c]{@{}c@{}}0.0221\\{\fontsize{9}{10.4}\selectfont $\pm$ 0.0058}\end{tabular} & \begin{tabular}[c]{@{}c@{}}0.0245\\{\fontsize{9}{10.4}\selectfont $\pm$ 0.0067}\end{tabular} & \begin{tabular}[c]{@{}c@{}}0.0240\\{\fontsize{9}{10.4}\selectfont $\pm$ 0.0061}\end{tabular} & \begin{tabular}[c]{@{}c@{}}0.0490\\{\fontsize{9}{10.4}\selectfont $\pm$ 0.0132}\end{tabular} & \begin{tabular}[c]{@{}c@{}}0.0176\\{\fontsize{9}{10.4}\selectfont $\pm$ 0.0046}\end{tabular} \\
OEF (fraction) & \begin{tabular}[c]{@{}c@{}}0.336\\{\fontsize{9}{10.4}\selectfont $\pm$ 0.038}\end{tabular} & \begin{tabular}[c]{@{}c@{}}0.344\\{\fontsize{9}{10.4}\selectfont $\pm$ 0.045}\end{tabular} & \begin{tabular}[c]{@{}c@{}}0.399\\{\fontsize{9}{10.4}\selectfont $\pm$ 0.050}\end{tabular} & \begin{tabular}[c]{@{}c@{}}0.378\\{\fontsize{9}{10.4}\selectfont $\pm$ 0.049}\end{tabular} & \begin{tabular}[c]{@{}c@{}}0.515\\{\fontsize{9}{10.4}\selectfont $\pm$ 0.036}\end{tabular} & \begin{tabular}[c]{@{}c@{}}0.324\\{\fontsize{9}{10.4}\selectfont $\pm$ 0.042}\end{tabular} \\
\(\chi_n\) (ppm) & \begin{tabular}[c]{@{}c@{}}-0.0174\\{\fontsize{9}{10.4}\selectfont $\pm$ 0.0166}\end{tabular} & \begin{tabular}[c]{@{}c@{}}-0.0208\\{\fontsize{9}{10.4}\selectfont $\pm$ 0.0186}\end{tabular} & \begin{tabular}[c]{@{}c@{}}0.0039\\{\fontsize{9}{10.4}\selectfont $\pm$ 0.0232}\end{tabular} & \begin{tabular}[c]{@{}c@{}}-0.0074\\{\fontsize{9}{10.4}\selectfont $\pm$ 0.0207}\end{tabular} & \begin{tabular}[c]{@{}c@{}}0.0436\\{\fontsize{9}{10.4}\selectfont $\pm$ 0.0241}\end{tabular} & \begin{tabular}[c]{@{}c@{}}-0.0270\\{\fontsize{9}{10.4}\selectfont $\pm$ 0.0169}\end{tabular} \\
\end{longtable}
Values are means of participant-level regional estimates (upper line) and intersubject SDs (lower line, preceded by \(\pm\); N = 41). CBF, cerebral blood flow; \(R_2\), transverse relaxation rate; DBV, deoxygenated blood volume; OEF, oxygen extraction fraction; \(\chi_n\), non-blood susceptibility.
}

\clearpage
{\small\setlength{\tabcolsep}{3pt}\renewcommand{\arraystretch}{1.2}
\begin{longtable}{@{}lcc@{}}
\caption{\textbf{Six-region omnibus comparisons.}}\label{tab:3}\\
\toprule
\textbf{Parameter (unit)} & \textbf{F(5, 200)} & \textbf{Holm-adjusted p-value} \\
\midrule\endhead\bottomrule\endlastfoot
CBF (mL/100 g/min) & 268.46 & 2.41 \(\times\) \(10^{-86}\) \\
\(R_2\) (s\(^{-1}\)) & 702.32 & 3.96 \(\times\) \(10^{-124}\) \\
DBV (fraction) & 251.27 & 3.68 \(\times\) \(10^{-84}\) \\
OEF (fraction) & 722.12 & 3.57 \(\times\) \(10^{-125}\) \\
\(\chi_n\) (ppm) & 418.34 & 2.45 \(\times\) \(10^{-103}\) \\
\end{longtable}
Repeated-measures ANOVA across six brain regions (N = 41). Holm correction was applied across the five MRI-derived parameters. ANOVA, analysis of variance. Parameter definitions are provided in Table~\ref{tab:2}. Adjusted p-values were recalculated from the reported F statistics (rounded to two decimal places).
}

\clearpage
{\small\setlength{\tabcolsep}{3pt}\renewcommand{\arraystretch}{1.2}
\begin{longtable}{@{}>{\raggedright\arraybackslash}p{.15\linewidth}>{\centering\arraybackslash}p{.13\linewidth}>{\centering\arraybackslash}p{.15\linewidth}>{\raggedright\arraybackslash}p{.49\linewidth}@{}}
\caption{\textbf{Group-level calibration and conditional estimates of microvascular oxygen transport properties.}}\label{tab:4}\\
\toprule
\textbf{Parameter} & \textbf{Value} & \textbf{Unit} & \textbf{Definition or calculation basis} \\
\midrule\endhead\bottomrule\endlastfoot
$\tilde{\kappa}^{\mathrm{AF}}$ & 28.47 & s\(^{-1}\) & Group-level autofocusing \\
$\tilde{p}_t^{\mathrm{AF}}$ & 26.78 & mmHg & Homeostatic tissue oxygen tension estimated by AF \\
$P^*$ & 0.01284 & cm/s & Calculated from reference series resistances \\
$\zeta$ & 0.3327 & --- & Inferred from \(\tilde{\kappa}^{\mathrm{AF}}\), \(P^*\) and \(\bar r\) \\
\end{longtable}
Group-level AF results and conditional estimates derived from the oxygen transport model. \(\tilde{p}_t^{\mathrm{AF}}\) is the AF estimate of homeostatic tissue oxygen tension. \(P^*\) is calculated from the reference diffusivities and wall permeability. \(\zeta\) is inferred using the reference microscopic model without imposing an external anatomical capillary fraction in the calibration.
}

\clearpage
{\small\setlength{\tabcolsep}{3pt}\renewcommand{\arraystretch}{1.2}
\begin{longtable}{@{}>{\raggedright\arraybackslash}m{.35\linewidth}>{\centering\arraybackslash}m{.20\linewidth}>{\centering\arraybackslash}m{.16\linewidth}>{\centering\arraybackslash}m{.23\linewidth}@{}}
\caption{\textbf{Individual-level autofocusing results (N = 41).}}\label{tab:5}\\
\toprule
\textbf{Parameter (unit)} & \textbf{Mean \(\pm\) SD} & \textbf{Median} & \textbf{Range} \\
\midrule\endhead\bottomrule\endlastfoot
$\tilde{\kappa}^{\mathrm{AF}}$ (s\(^{-1}\)) & \begin{tabular}[c]{@{}c@{}}27.80\\{\fontsize{9}{10.4}\selectfont $\pm$ 5.15}\end{tabular} & 26.08 & 21.63--51.26 \\
$\tilde{p}_t^{\mathrm{AF}}$ (mmHg) & \begin{tabular}[c]{@{}c@{}}26.27\\{\fontsize{9}{10.4}\selectfont $\pm$ 2.44}\end{tabular} & 25.61 & 20.99--33.06 \\
Interregional SD (mmHg) & \begin{tabular}[c]{@{}c@{}}0.302\\{\fontsize{9}{10.4}\selectfont $\pm$ 0.117}\end{tabular} & 0.310 & 0.077--0.504 \\
$\zeta$ & \begin{tabular}[c]{@{}c@{}}0.3249\\{\fontsize{9}{10.4}\selectfont $\pm$ 0.0602}\end{tabular} & 0.3047 & 0.2527--0.5990 \\
\end{longtable}
For each participant, AF used the mean CBF, OEF, and DBV in each of the six ROIs. The table reports across-participant means (upper line), SDs (lower line, preceded by \(\pm\)), medians, and ranges. Interregional SD is the within-participant population SD across six fitted regional oxygen tensions; the across-participant SD uses N - 1. \(\zeta\) is a conditional estimate under the reference microscopic model. \(\tilde{p}_t^{\mathrm{AF}}\) is the AF estimate of homeostatic tissue oxygen tension for each participant.
}

\clearpage
{\small\setlength{\tabcolsep}{3pt}\renewcommand{\arraystretch}{1.2}
\begin{longtable}{@{}>{\raggedright\arraybackslash}p{.13\linewidth}>{\raggedright\arraybackslash}p{.20\linewidth}*{6}{c}@{}}
\caption{\textbf{Regional calibration results.}}\label{tab:6}\\
\toprule
\textbf{Method} & \textbf{Parameter} & \textbf{cGM} & \textbf{Thalamus} & \textbf{Caudate} & \textbf{Putamen} & \textbf{Pallidum} & \textbf{WM} \\
\midrule\endhead\bottomrule\endlastfoot
 & Voxel count & 46,281 & 2,111 & 1,447 & 2,019 & 744 & 66,727 \\
\addlinespace[3pt]
AF\vphantom{\shortstack[l]{AF with\\LORO}} & $\tilde{\kappa}^{\mathrm{AF}}$ (s$^{-1}$) & 28.47 & 28.47 & 28.47 & 28.47 & 28.47 & 28.47 \\
 & $\tilde{p}_{t,i}^{\mathrm{AF}}$ (mmHg) & 26.73 & 26.90 & 26.98 & 26.57 & 26.73 & 26.78 \\
 & $R^2$ & 0.838 & 0.848 & 0.789 & 0.908 & 0.901 & 0.850 \\
 & RMSE (mmHg) & 0.661 & 0.744 & 0.776 & 0.580 & 0.812 & 0.753 \\
\addlinespace[3pt]
\shortstack[l]{AF with\\LORO} & $\tilde{\kappa}_{\mathrm{LORO}}^{\mathrm{AF}}$ (s$^{-1}$) & 28.38 & 28.62 & 28.27 & 28.41 & 29.35 & 28.48 \\
 & $\tilde{p}_{t,i,\mathrm{LORO}}^{\mathrm{AF}}$ (mmHg) & 26.67 & 26.99 & 26.86 & 26.53 & 27.06 & 26.78 \\
 & $R^2$ & 0.837 & 0.848 & 0.788 & 0.908 & 0.896 & 0.850 \\
 & RMSE (mmHg) & 0.662 & 0.743 & 0.777 & 0.580 & 0.832 & 0.753 \\
\addlinespace[3pt]
LR\vphantom{\shortstack[l]{AF with\\LORO}} & $\tilde{\kappa}_i^{\mathrm{LR}}$ (s$^{-1}$) & 32.34 & 29.10 & 30.54 & 28.50 & 26.02 & 32.70 \\
 & $\tilde{p}_{t,i}^{\mathrm{LR}}$ (mmHg) & 29.07 & 27.31 & 28.04 & 26.58 & 25.65 & 29.38 \\
 & $R^2$ & 0.854 & 0.848 & 0.793 & 0.908 & 0.907 & 0.869 \\
 & RMSE (mmHg) & 0.628 & 0.743 & 0.768 & 0.580 & 0.784 & 0.703 \\
\end{longtable}
Tissue-fraction-weighted fits to group maps. The regional homeostatic estimates are the fitted intercepts. For AF and AF with LORO, the slope is fixed by the six-region or five-region calibration, respectively. Each intercept equals the weighted regional mean of the reconstructed \(p_t\) for that slope. LR estimates both slope and intercept independently in each region. The shared six-region estimate \(\tilde{p}_t^{\mathrm{AF}}\) is 26.78 mmHg (Table~\ref{tab:4}). The interregional SD is 0.131 mmHg.
}